\documentclass[a4paper,american,floatfix,superscriptaddress,twoside,%
aps,%
reprint
]{revtex4-2}%
\usepackage[T1]{fontenc}
\usepackage{multirow}
\usepackage{graphicx}%
\usepackage[utf8]{inputenc}
\usepackage{hyperref, hypernat}
\usepackage[ams,todos]{CMImacros}
\usepackage[boxed]{algorithm2e}
\usepackage{tabularx}
\usepackage{longtable}
\usepackage{booktabs}
\usepackage{xcolor}
\usepackage{tikz}
\usetikzlibrary{positioning,arrows.meta,fit,backgrounds,calc}
\usepackage[frozencache,cachedir=.]{minted}

\newcommand{\cfeldesy}{\affiliation{Center for Free-Electron Laser Science CFEL, Deutsches
      Elektronen-Synchrotron DESY, Notkestr. 85, 22607 Hamburg, Germany}}%
  \newcommand{\stuttgartchem}{\affiliation{Institute for Theoretical Chemistry, University of Stuttgart, Pfaffenwaldring 55, 70569 Stuttgart, Germany}}%

\newcommand{\ysemail}{\email[Email:~]{yahya.saleh@robochimps.com}}%
\newcommand{\chimpsweb}{\homepage[\\ URL:~]{https://github.com/robochimps}}%

\SetAlCapSkip{\abovecaptionskip}
\begin{document}

\title{Pyhami: a Python package for differentiable rotational-vibrational
Hamiltonians in arbitrary coordinates}%
\author{Yahya Saleh}
\ysemail\chimpsweb\noaffiliation%
\author{Álvaro Fernández Corral}\noaffiliation
\author{Emil Vogt}\cfeldesy %
\author{Andrey Yachmenev} \stuttgartchem

\date{\today}

\begin{abstract}

  The variational optimization of molecule-specific vibrational
coordinates and their use in downstream tasks require differentiable software
for the construction of the underlying rotational-vibrational Hamiltonians. This is hindered
by the fact that many existing potential energy surfaces and kinetic energy
operators are implemented in programming languages with little support for automatic
differentiation. The reuse of potential energy surfaces in new coordinates is further
hindered by the lack of common standards for their distribution and for the definition
of their coordinate systems. We present \texttt{Pyhami}, a Python package for
the automated construction of differentiable rotational-vibrational Hamiltonians in
arbitrary coordinates using JAX. The kinetic energy operator is constructed in a general
form using the $G$-matrix formalism. The potential energy surfaces are implemented
either as native Python functions or as wrappers around Fortran libraries.
Foreign code is differentiated at the
LLVM intermediate-representation level using the \texttt{Enzyme} automatic-differentiation tool. Each surface is distributed together with an explicit definition
of its coordinate system and is maintained under version control and testing, which
makes \texttt{Pyhami} a shared resource for the community.
The implementation is available at \url{https://github.com/robochimps/pyhami}.
\end{abstract}

\maketitle

\section{Introduction}

The choice of vibrational coordinates strongly influences the efficiency of rovibrational calculations.
A particularly important consideration is the separability of the vibrational
Hamiltonian in the chosen vibrational coordinates,
since many variational and perturbative methods employ direct product basis
sets~\cite{Rey_JCP159_2023, Schroeder_VibDynMol_2022,
Worth_CompPhysComm248_2020, Erfort_JCP152_2020, Yurchenko:JMS245:126,
Matyus:JCP130:134112, Meyer:MCTDH:2009, Wang_JPCA119_2015, Bowman:IRPC22:533,
Christiansen:JCP120:2140, Hansen:JCTC6:235, Christiansen:JCP120:2149,
Saleh:CAOT20:21, Saleh:arXiv2604:16975}.
Separability is also important for constructing accurate potential energy surfaces (PESs)~\cite{Schneider_JCP161_2024, Mitra_PCCP26_2024, Hellmers_PCCP26_2024, Oenen_JCP160_2024, Zhanserkeev_JCTC19_2023, Panek_JCP15_2019, Ziegler_JCTC15_2019, Koenig_JCP145_2016, Zimmerman_JCTC12_2016, Panek_CPC15_2014, Cheng_JCP141_2014}, as representations involving fewer high-order mode couplings can substantially reduce the number of electronic-structure calculations required.

No coordinate system is universally optimal, as different choices entail different trade-offs in the complexity of the kinetic energy operator (KEO) and the PES.
Rectilinear coordinates simplify the KEO, but often introduce stronger high-order couplings in the PES.
Curvilinear coordinates~\cite{Wang:JCP129:234102,Gatti:JCP108:8804, Leforestier:JCP114:2099,Bramley:JCP98:1378,Iung:IJQC106:130, Gatti:PhysRep484:1, Klinting:JCTC16:4505} generally better describe anharmonic motion and yield more compact PES representations, but lead to a more complicated KEO~\cite{Yachmenev:JCP143:014105, Bramley_MolPhys73_1991}.
The optimal compromise depends on the molecule, the vibrational states of interest, and the computational method employed.

Rather than accepting the compromises imposed by a fixed coordinate system, one can optimize the coordinates for a particular molecule and set of vibrational states.
Invertible neural networks provide a flexible parameterization of such transformations.
We have demonstrated that coordinates parameterized by such networks can improve
the accuracy and convergence rate of vibrational configuration-interaction
calculations by several orders of magnitude~\cite{Saleh:JCTC21:5221,
Vogt:JCP163:15, Vogt:JCTC2212:6137}.
This approach extends earlier coordinate optimization schemes based on less expressive functional forms~\cite{Thompson:JCP77:3031, Mayrhofer:TCA92:107,Zuniga:JCP122:224319, Zuniga:JCP115:139, Bulik:JCP147:044110, Bowman:JCP90:2708, Bacic:JCP90:3606, Yagi:JCP137:204118,
Thomsen:JCP140:154102, Chan:JCTC8:6} and has since been applied to $N$-mode Hamiltonians within vibrational self-consistent field theory~\cite{Yachmenev_JCP165_2026, Yachmenev_JCP165_2026_2}, as well as within the variational Monte Carlo method~\cite{Zhang_JCP161_2024}.

Despite these advances, the practical application of optimized coordinates remains challenging.
Optimizing coordinate transformations, or even systematically comparing different coordinate systems, requires software capable of constructing rovibrational Hamiltonians in arbitrary coordinates.
For gradient-based optimization, this construction must also be fully
differentiable, allowing the computation of derivatives of the Hamiltonian and, ultimately, the energies with respect to the parameters defining the coordinate
transformation.
Established rovibrational packages, such as TROVE~\cite{Yurchenko:JMS245:126,
Yachmenev:JCP143:014105}, GENIUSH~\cite{Matyus:JCP130:134112},
MULTIMODE~\cite{Bowman:IRPC22:533,
Carter:JCP108:11,Carter:TCA100:1,Carter:JCP131:22}, MidasCpp~\cite{Thomsen:JCP140:154102,Thomsen:CPL610:288}, and a few
others~\cite{Avila:JCP150:174107}, provide some flexibility in the
choice of coordinates, but are not designed for end-to-end differentiation
through coordinate-dependent Hamiltonians.

The KEO and PES contributions present different challenges in this respect.
The general KEO can be constructed from a mapping between internal and Cartesian coordinates using automatic differentiation (AD), avoiding the need for coordinate-specific implementations.
Such a formulation can support a variety of operator representations, including direct grid-based evaluation, Taylor expansions~\cite{Yachmenev:JCP163:7, Bader_JCP159_2023, Yachmenev:JCP143:014105, Yurchenko:JMS245:126}, fitted sum-of-products representations~\cite{Schroeder_JCP152_2020, Schroeder_JCP147_2017, Ziegler_JCP144_2016, Sadri_JCP141_2014}, and automatic sum-of-products propagation~\cite{Yachmenev:arXiv2612:28955}.
The PES is more difficult to integrate into a differentiable computational framework.
Many highly accurate spectroscopic PESs are implemented in Fortran or C/C++ and contain complex control flow that cannot be differentiated directly by standard machine learning frameworks.
Although AD tools for compiled languages are available~\cite{Charpentier_Rapsodia_2009, Yachmenev:JCP143:014105,autodiff_tools}, connecting these implementations to coordinate optimization remains technically challenging and may require substantial modifications or custom interfaces.
A general framework must combine the flexibility of modern differentiable programming with the ability to reuse existing high-quality PES implementations.

  Coordinate optimization also places requirements on how PESs are defined and shared.
During optimization, the PES must be evaluated in coordinates that may differ substantially from those used for its original construction.
This requires a consistent and explicit description of the coordinate system in which each PES is defined, together with transformations between different coordinate representations.
More broadly, the reuse of PESs is hindered by the lack of common standards for their distribution, documentation, and integration into rovibrational calculations.
Although many highly accurate surfaces were developed and published, their implementations are often distributed as supplementary source code, with no common infrastructure for version control, testing, issue tracking, and community-driven improvements.

Here, we introduce \texttt{Pyhami}, an open-source Python package for the automated construction of fully differentiable rovibrational Hamiltonians in arbitrary coordinates.
Built on \texttt{JAX}~\cite{jax2018github}, a framework for high-performance
numerical computing through AD, \texttt{Pyhami} supports automatic batching,
parallelization, and just-in-time (JIT) compilation.
The underlying methods, however, rely only on AD and are not specific to \texttt{JAX}.
Its general KEO implementation uses AD to construct the $G$-matrix and pseudopotential from a mapping between internal and Cartesian
coordinates.
PESs can be supplied as native Python functions or through compiled Fortran libraries, with derivatives generated using \texttt{Enzyme}~\cite{Moses:Neurips2020:12472,Moses:ICHPC2021:61,Moses:ICHPC2022:60}, an AD tool operating on the LLVM intermediate representation (IR).
This enables existing high-quality PES implementations to be incorporated into differentiable calculations without modifying their source code.

\texttt{Pyhami} further provides a unified framework for defining, transforming, and optimizing vibrational coordinates.
Any base coordinate system can be composed with an invertible transformation
parameterized by, \eg, a neural network.
The KEO and the PES are then evaluated directly in the new coordinates, without manual Jacobian derivations or changes to the PES code.
Finally, \texttt{Pyhami} serves as a shared repository for PESs.
Each surface is distributed together with an explicit definition of its coordinate system and body-fixed frame, and is exposed through a uniform interface that returns the energy in cm$^{-1}$ in any coordinate system supported by the package.
The surfaces are maintained in a public repository with version control, issue tracking, and tests.
Likewise, pre-optimized coordinate systems are distributed as
ready-to-use models through the Hugging Face Hub. 
\section{Theory of rovibrational Hamiltonian construction}\label{sec:theory}

The general form of the rovibrational KEO is given by
\begin{align*}
\hat{T} = \frac{1}{2}\sum_{\lambda,\mu=1}^{M+6}p_\lambda^\dagger G_{\lambda\mu}(\boldsymbol{\xi})p_\mu + U(\boldsymbol{\xi}),
\end{align*}
where $p_{\lambda=1..M+6}=\{-i\hbar\partial/\partial\xi_1$, $...$, $-i\hbar\partial/\partial\xi_M$, $\hat{J}_x$, $\hat{J}_y$, $\hat{J}_z$,$-i\hbar\partial/\partial X_\text{cm}$, $-i\hbar\partial/\partial Y_\text{cm}$, $-i\hbar\partial/\partial Z_\text{cm}\}$ are the momentum operators conjugate to the $M$ vibrational coordinates $\boldsymbol{\xi}=(\xi_1,\xi_2,\ldots,\xi_{M})$, three Cartesian components of the rotational angular momentum operator $\mathbf{J}$, and three Cartesian momentum operators of the overall translation.
The mass-weighted contravariant metric tensor $G_{\lambda\mu}$ and pseudopotential $U$ can be computed as~\cite{Sorensen:LargeAmplitudes:1979, Matyus:JCP130:134112}
\begin{align}
&G_{\lambda\mu}=[g^{-1}]_{\lambda\mu}, \label{eq:G} \\
&g_{\lambda\mu}=\sum_{i=1}^N\sum_{\alpha=x,y,z} m_i\, t_{i\alpha,\lambda} \,t_{i\alpha,\mu}, \label{eq:metric_tensor}\\
&U =\frac{\hbar^2}{32}\sum_{\lambda,\mu=1}^{M}\left[ \frac{G_{\lambda\mu}}{d^2} \frac{\partial d}{\partial \xi_\lambda}\frac{\partial d}{\partial\xi_\mu} + 4\frac{\partial}{\partial \xi_\lambda}\left( \frac{G_{\lambda\mu}}{d} \frac{\partial d}{\partial\xi_\mu} \right) \right], \label{eq:U}
\end{align}
where $d=\det(g_{\lambda\mu})$ and the normalisation with vibrational volume element $d\tau = d\xi_1\ldots d\xi_M$ is adopted.
In the center-of-mass frame the translational block of $g$ is constant and decoupled, so it only rescales $d$ and drops out of $U$.
The $t_{i\alpha,\lambda}$ vectors are defined in terms of the Cartesian coordinates $r_{i\alpha}$ ($\alpha=x,y,z$) of the $i=1..N$ atoms in the molecule, as
\begin{align}
t_{i\alpha,\lambda} &= \frac{\partial r_{i\alpha}}{\partial\xi_\lambda},~~~(\lambda = 1..M), \label{eq:t_vector1}\\
t_{i\alpha,M+\beta} &= \sum_{\gamma=x,y,z} \epsilon_{\alpha\beta\gamma}r_{i\gamma},~~~(\beta=x,y,z), \label{eq:t_vector2} \\
  t_{i\alpha,M+3+\beta} &=\delta_{\alpha\beta},~~~(\beta=x,y,z),\label{eq:t_vector3}
\end{align}
for vibrational, rotational, and translational coordinates, respectively, where $\epsilon_{\alpha\beta\gamma}$ is the three-dimensional Levi-Civita symbol producing the cross product of vectors.
The pseudopotential $U$ is a scalar operator that can be combined with the PES to avoid the need for evaluating and storing additional integrals.

These expressions establish a general procedure for constructing the KEO from a
single mapping, $\mathbf{r}=\mathbf{f}(\boldsymbol \xi)$, which
specifies the Cartesian coordinates of atoms, $r_{i\alpha}$, in a body-fixed
frame as functions of the
internal vibrational coordinates, $\xi_\lambda$ ($\lambda=1..M$). The mapping
$\mathbf{f}$ implicitly defines the embedding of the body-fixed frame.
Derivatives of the mapping $\mathbf{f}$ determine the vibrational
$t$-vectors, which, together with the rotational and translational $t$-vectors, are used in constructing the metric tensor, its inverse, and the pseudopotential.

AD therefore makes it possible to construct the KEO without deriving and implementing coordinate-specific analytical expressions.

The same formulation extends directly to arbitrary invertible transformations of the vibrational coordinates.
Consider an invertible transformation
$\tilde{\boldsymbol{\xi}}=\mathbf{h}(\boldsymbol{\xi})$. The Cartesian geometry expressed in the new coordinates is obtained by the composition of the original mapping with the inverse transformation, $\mathbf{r} = \mathbf{f}(\mathbf{h}^{-1}(\tilde{\boldsymbol\xi})) \equiv \tilde{\mathbf{f}}(\tilde{\boldsymbol\xi})$. The KEO in the new coordinate set can be built using only the intermediate mappings $\mathbf{f}$ and $ \mathbf{h}$. By the chain rule,
the corresponding vibrational $t$-vectors transform  as
\begin{align}
  \tilde{t}_{i\alpha,\lambda} = \sum_{\mu=1}^{M} t_{i\alpha,\mu}\,[\nabla\mathbf{h}^{-1}]_{\mu\lambda}, \qquad
[\nabla\mathbf{h}^{-1}]_{\mu\lambda}=\partial\xi_\mu/\partial\tilde{\xi}_\lambda,
\label{eq:t_transformed}
\end{align}
where $\nabla\mathbf{h}^{-1}$ is the Jacobian of the inverse coordinate transformation, evaluated at $\tilde{\boldsymbol{\xi}}$.
The rotational and translational $t$-vectors remain unchanged and are evaluated at the transformed
Cartesian geometry.  Introducing the block diagonal matrix $S=\mathrm{diag}(\nabla\mathbf{h}^{-1},\mathbf{1}_6)$,
the metric tensors transform as
\begin{align}
  \label{eq:metric_transformed}
  \tilde{g} &= S^{\mathrm{T}} g\, S, \qquad
  \tilde{G} = S^{-1} G\, S^{-\mathrm{T}},
\end{align}
with
\begin{align}
  \tilde{d} = \det\tilde{g} &= (\det\nabla\mathbf{h}^{-1})^2\, d.
  \label{eq:det_transformed}
\end{align}
Consequently, the pseudopotential in the transformed coordinates depends not
only on the original metric but also on derivatives of the coordinate
transformation up to third order, since $\tilde U$ contains second derivatives
of $\tilde d$, which in turn contain $\det\nabla\mathbf{h}^{-1}$.

None of these expressions need to be implemented
analytically. AD can instead be applied directly to the composed Cartesian mapping, $\mathbf{f}(\mathbf{h}^{-1}(\tilde{\boldsymbol{\xi}}))$,
to obtain the transformed $t$-vectors, $\tilde{t}$. The metric tensor, its inverse $\tilde{G}$, and pseudopotential $\tilde{U}$ are then constructed for any coordinate mapping $\tilde{\mathbf{f}}$ using exactly the same procedure as for the original coordinates.
This property is useful when $\mathbf{h}$ is parameterized by, \eg, a neural network, since the resulting Hamiltonian can be differentiated with respect to the parameters of the coordinate transformation.

The full rovibrational Hamiltonian is $\hat H = \hat T + \hat V$, where $\hat V$ acts by
multiplication with the PES $V$, a scalar function of the nuclear geometry, typically
supplied in Cartesian coordinates or in a chosen set of internal coordinates.
Unlike the KEO, the PES transforms trivially and requires no metric-dependent correction under a change of coordinates.
If $V(\boldsymbol{\xi})$ denotes the potential evaluated at the internal
coordinates $\boldsymbol{\xi}$, its representation in the transformed coordinates
$\tilde{\boldsymbol{\xi}}=\mathbf{h}(\boldsymbol{\xi})$ is the composition
$\tilde V(\tilde{\boldsymbol{\xi}}) = V\big(\mathbf{h}^{-1}(\tilde{\boldsymbol{\xi}})\big)$.

\section{Implementation and examples}
\texttt{Pyhami} is organized around four abstractions: coordinate systems, the KEO,
PESs and dipole moment surfaces (DMSs), and coordinate
transformations. A coordinate system defines a mapping from internal vibrational coordinates to
Cartesian coordinates in a body-fixed frame. The package provides several coordinate systems for different
molecular topologies, with default body-fixed frames that can be
replaced by alternative embeddings. The KEO is constructed automatically from the Cartesian mapping using
AD, eliminating the need for coordinate-specific derivations.
PESs and DMSs can be implemented natively in JAX or as interfaces to
existing Fortran code.
Any coordinate system can be composed with a
parameterized invertible transformation, giving a new coordinate system in
which the KEO, PES and DMS are evaluated without modifying their implementations. The resulting
Hamiltonian is differentiable with respect to both the geometry and the
parameters of the transformation.

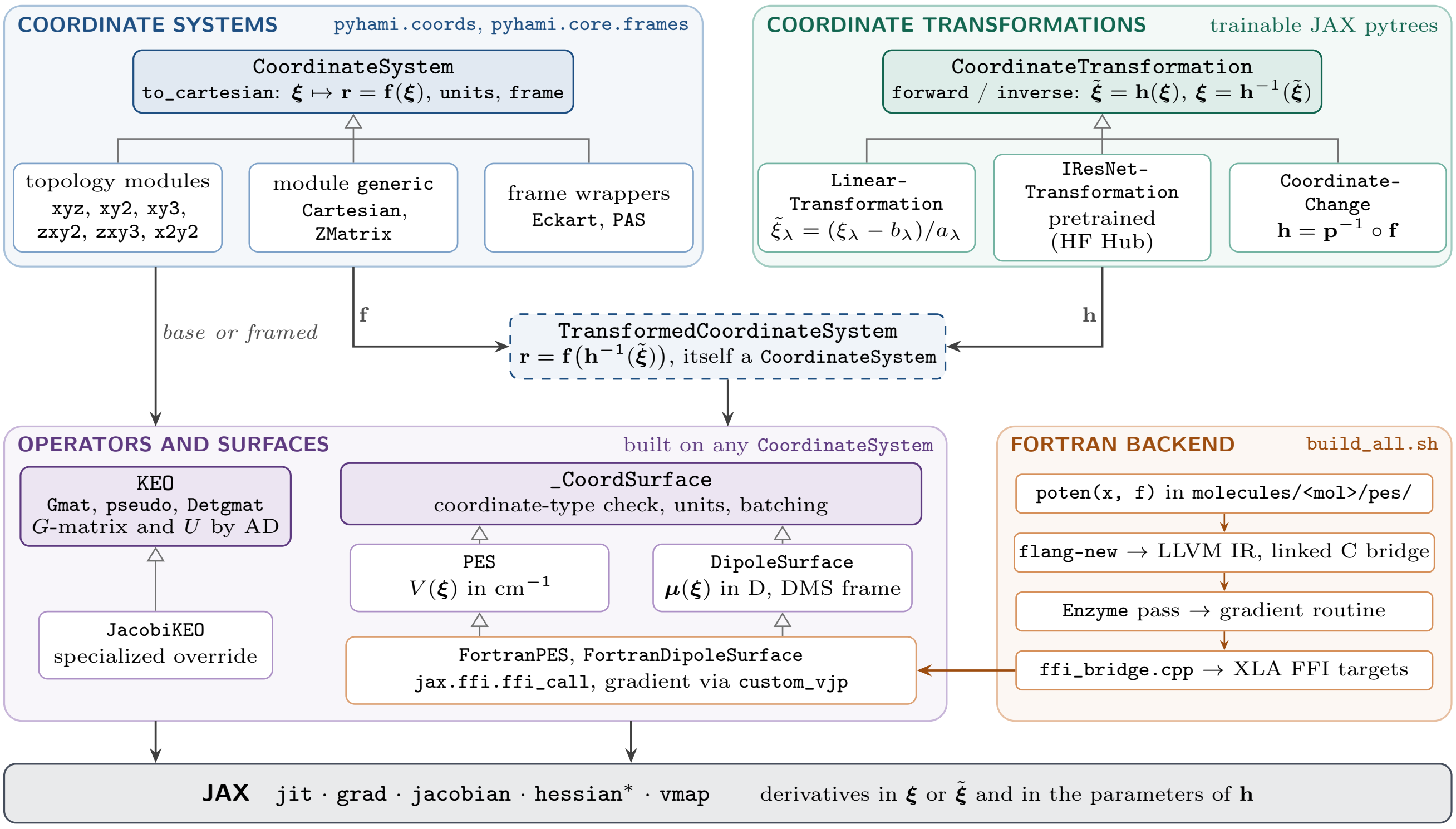
\begin{figure*}[t]
\centering
\definecolor{pyCoord}{RGB}{38,99,163}
\definecolor{pyTrans}{RGB}{22,128,100}
\definecolor{pyOp}{RGB}{118,72,160}
\definecolor{pyFort}{RGB}{196,96,20}
\definecolor{pyJax}{RGB}{70,78,92}
\begin{tikzpicture}[
  font=\footnotesize,
  >={Stealth[length=5pt,width=4pt]},
  panel/.style={fill=#1!5, draw=#1!40, rounded corners=6pt, line width=0.6pt},
  ptitle/.style={anchor=north west, font=\scriptsize\bfseries\sffamily,
                 text=#1!80!black, inner sep=0pt},
  cls/.style={draw=#1!80!black, fill=#1!14, rounded corners=3pt,
              line width=0.6pt, align=center, inner sep=3pt},
  sub/.style={draw=#1!60, fill=white, rounded corners=3pt, line width=0.5pt,
              align=center, inner sep=2.5pt, font=\scriptsize,
              minimum height=10.5mm},
  isa/.style={draw=black!55, line width=0.5pt,
              -{Triangle[open,length=5pt,width=6pt]}},
  bus/.style={draw=black!55, line width=0.5pt},
  flow/.style={->, draw=black!75, line width=0.7pt},
  lab/.style={font=\scriptsize\itshape, text=black!70, inner sep=1.5pt},
]
\begin{scope}[on background layer]
  \draw[panel=pyCoord] (0,0.85)    rectangle (8.3,-2.25);
  \draw[panel=pyTrans] (8.9,0.85)  rectangle (17.2,-2.25);
  \draw[panel=pyOp]    (0,-4.15)   rectangle (11.2,-7.65);
  \draw[panel=pyFort]  (11.8,-4.15) rectangle (17.2,-7.65);
\end{scope}
\node[ptitle=pyCoord] at (0.15,0.72)   {COORDINATE SYSTEMS};
\node[ptitle=pyTrans] at (9.05,0.72)   {COORDINATE TRANSFORMATIONS};
\node[ptitle=pyOp]    at (0.15,-4.27) {OPERATORS AND SURFACES};
\node[ptitle=pyFort]  at (11.95,-4.27){FORTRAN BACKEND};
\node[anchor=north east, font=\scriptsize, text=pyCoord!80!black, inner sep=0pt]
     at (8.15,0.72) {\texttt{pyhami.coords}, \texttt{pyhami.core.frames}};
\node[anchor=north east, font=\scriptsize, text=pyTrans!80!black, inner sep=0pt]
     at (17.05,0.72) {trainable JAX pytrees};
\node[anchor=north east, font=\scriptsize, text=pyOp!80!black, inner sep=0pt]
     at (11.05,-4.27) {built on any \texttt{CoordinateSystem}};
\node[anchor=north east, font=\scriptsize, text=pyFort!80!black, inner sep=0pt]
     at (17.05,-4.27) {\texttt{build\_all.sh}};

\node[cls=pyCoord, minimum width=5.2cm] (cs) at (4.15,-0.05)
  {\texttt{CoordinateSystem}\\[-1pt]
   {\scriptsize\texttt{to\_cartesian}: $\boldsymbol{\xi}\mapsto\mathbf{r}=\mathbf{f}(\boldsymbol{\xi})$,\ \texttt{units}, \texttt{frame}}};
\node[sub=pyCoord, text width=2.3cm] (topo) at (1.35,-1.55)
  {topology modules\\[1pt]
   \texttt{xyz}, \texttt{xy2}, \texttt{xy3},\\ \texttt{zxy2}, \texttt{zxy3}, \texttt{x2y2}};
\node[sub=pyCoord, text width=2.3cm] (gen) at (4.15,-1.55)
  {module \texttt{generic}\\[1pt]
   \texttt{Cartesian},\\ \texttt{ZMatrix}};
\node[sub=pyCoord, text width=2.3cm] (frm) at (6.95,-1.55)
  {frame wrappers\\[1pt]
   \texttt{Eckart}, \texttt{PAS}};
\path (cs.south) ++(0,-0.3) coordinate (csj);
\draw[bus] (topo.north) |- (csj) -| (frm.north);
\draw[bus] (gen.north) -- (csj);
\draw[isa] (csj) -- (cs.south);

\node[cls=pyTrans, minimum width=5.2cm] (ct) at (13.05,-0.05)
  {\texttt{CoordinateTransformation}\\[-1pt]
   {\scriptsize\texttt{forward} / \texttt{inverse}: $\tilde{\boldsymbol{\xi}}=\mathbf{h}(\boldsymbol{\xi})$, $\boldsymbol{\xi}=\mathbf{h}^{-1}(\tilde{\boldsymbol{\xi}})$}};
\node[sub=pyTrans, text width=2.4cm] (lin) at (10.25,-1.55)
  {\texttt{Linear-}\\\texttt{Transformation}\\[1pt]
   \mbox{$\tilde\xi_\lambda=(\xi_\lambda-b_\lambda)/a_\lambda$}};
\node[sub=pyTrans, text width=2.4cm] (irn) at (13.05,-1.55)
  {\texttt{IResNet-}\\\texttt{Transformation}\\[1pt]
   pretrained (HF Hub)};
\node[sub=pyTrans, text width=2.4cm] (chg) at (15.85,-1.55)
  {\texttt{Coordinate-}\\\texttt{Change}\\[1pt]
   \mbox{$\mathbf{h}=\mathbf{p}^{-1}\circ\mathbf{f}$}};
\path (ct.south) ++(0,-0.3) coordinate (ctj);
\draw[bus] (lin.north) |- (ctj) -| (chg.north);
\draw[bus] (irn.north) -- (ctj);
\draw[isa] (ctj) -- (ct.south);

\node[cls=pyCoord, fill=pyCoord!7, draw=pyCoord!80!black, dashed,
      minimum width=5.0cm] (tcs) at (8.6,-3.2)
  {\texttt{TransformedCoordinateSystem}\\[-1pt]
   {\scriptsize$\mathbf{r}=\mathbf{f}\bigl(\mathbf{h}^{-1}(\tilde{\boldsymbol{\xi}})\bigr)$, itself a \texttt{CoordinateSystem}}};
\draw[flow] (4.15,-2.25) |- node[lab, pos=0.3, right] {$\mathbf{f}$} (tcs.west);
\draw[flow] (13.05,-2.25) |- node[lab, pos=0.3, left] {$\mathbf{h}$} (tcs.east);

\node[cls=pyOp, text width=3.0cm] (keo) at (1.8,-5.1)
  {\texttt{KEO}\\[-1pt]
   {\scriptsize\texttt{Gmat}, \texttt{pseudo}, \texttt{Detgmat}\\[-2pt]$G$-matrix and $U$ by AD}};
\node[sub=pyOp, text width=2.6cm, minimum height=8mm] (jkeo) at (1.8,-6.75)
  {\texttt{JacobiKEO}\\[1pt] specialized override};
\draw[isa] (jkeo.north) -- (keo.south);

\node[cls=pyOp, minimum width=6.9cm] (srf) at (7.45,-4.95)
  {\texttt{\_CoordSurface}\\[-1pt]
   {\scriptsize coordinate-type check, units, batching}};
\node[sub=pyOp, text width=2.9cm, minimum height=8mm] (pes) at (5.65,-5.95)
  {\texttt{PES}\\[1pt] $V(\boldsymbol{\xi})$ in cm$^{-1}$};
\node[sub=pyOp, text width=2.9cm, minimum height=8mm] (dms) at (9.25,-5.95)
  {\texttt{DipoleSurface}\\[1pt] $\boldsymbol{\mu}(\boldsymbol{\xi})$ in D, DMS frame};
\draw[isa] (pes.north) -- (pes.north |- srf.south);
\draw[isa] (dms.north) -- (dms.north |- srf.south);
\node[sub=pyFort, text width=6.6cm, minimum height=8mm] (fsrf) at (7.45,-7.05)
  {\texttt{FortranPES}, \texttt{FortranDipoleSurface}\\[1pt]
   \texttt{jax.ffi.ffi\_call}, gradient via \texttt{custom\_vjp}};
\draw[isa] (fsrf.north -| pes.south) -- (pes.south);
\draw[isa] (fsrf.north -| dms.south) -- (dms.south);

\draw[flow] (1.8,-2.25) -- node[lab, right, pos=0.42] {base or framed} (1.8,-4.15);
\draw[flow] (tcs.south) -- (tcs.south |- 0,-4.15);

\begin{scope}[every node/.style={draw=pyFort!70, fill=white, rounded corners=2pt,
              line width=0.5pt, font=\scriptsize, minimum width=4.95cm,
              minimum height=4.6mm, inner sep=1.5pt}]
  \node (f1) at (14.5,-4.95) {\texttt{poten(x, f)} in \texttt{molecules/<mol>/pes/}};
  \node (f2) at (14.5,-5.65) {\texttt{flang-new} $\to$ LLVM IR, linked C bridge};
  \node (f3) at (14.5,-6.35) {\texttt{Enzyme} pass $\to$ gradient routine};
  \node (f4) at (14.5,-7.05) {\texttt{ffi\_bridge.cpp} $\to$ XLA FFI targets};
\end{scope}
\foreach \a/\b in {f1/f2,f2/f3,f3/f4}
  \draw[->, draw=pyFort!80!black, line width=0.5pt,
        >={Stealth[length=3.5pt,width=3pt]}] (\a.south) -- (\b.north);
\draw[flow, draw=pyFort!80!black] (f4.west) -- (fsrf.east);

\node[draw=pyJax, fill=pyJax!12, rounded corners=4pt, line width=0.6pt,
      minimum width=17.2cm, minimum height=7mm, anchor=north] (jax) at (8.6,-8.15)
  {\textsf{\bfseries JAX}\quad
   \texttt{jit}\ \textperiodcentered\ \texttt{grad}\ \textperiodcentered\
   \texttt{jacobian}\ \textperiodcentered\ \texttt{hessian}$^{\ast}$\ \textperiodcentered\
   \texttt{vmap}\qquad
   {\scriptsize derivatives in $\boldsymbol{\xi}$ or $\tilde{\boldsymbol{\xi}}$ and in the parameters of $\mathbf{h}$}};
\draw[flow] (keo.south |- 0,-7.65) -- (keo.south |- jax.north);
\draw[flow] (7.45,-7.65) -- (7.45,-8.15);
\end{tikzpicture}%
\caption{\label{fig:architecture}Class-level structure of \texttt{Pyhami}.
Open triangles point from a subclass to its base class, and filled arrows show
how objects are passed to one another. A \texttt{CoordinateSystem} supplies the
differentiable map $\mathbf{f}$ from the internal coordinates
$\boldsymbol{\xi}$ to the Cartesian geometry $\mathbf{r}$. Concrete coordinate
systems are grouped in topology modules, the topology-independent classes
reside in the \texttt{generic} module, and frame wrappers replace the default
body-fixed frame. A \texttt{CoordinateTransformation} defines an invertible map
$\tilde{\boldsymbol{\xi}}=\mathbf{h}(\boldsymbol{\xi})$, and composing it with a
coordinate system yields a \texttt{TransformedCoordinateSystem}, which is again
a \texttt{CoordinateSystem}. The KEO, PESs, and DMSs accept any coordinate
system, so that their implementations are not modified by a transformation. Fortran surfaces are
compiled to LLVM IR, differentiated by \texttt{Enzyme}, and exposed to JAX
through the XLA foreign function interface (FFI). All objects are compatible with the JAX transformations
listed at the bottom. $^{\ast}$\texttt{hessian} is available only for JAX-native
surfaces.}
\end{figure*}

Each abstraction in \texttt{Pyhami} is implemented as a Python class with
operations compatible with JAX.
Consequently, the JAX transformations \texttt{jit}, \texttt{grad}, \texttt{jacobian}, \texttt{hessian}, and \texttt{vmap} can be applied to these classes and combined with one another without additional implementation effort.
The transformation \texttt{jit} performs JIT compilation using Acceleration
Linear Algebra (XLA), a compiler that translates JAX programs into machine code.
The transformations \texttt{grad}, \texttt{jacobian}, and \texttt{hessian} compute derivatives, and \texttt{vmap} vectorizes a function over a batch of inputs.
\autoref{fig:architecture} summarizes how these abstractions are composed.

\subsection{Cartesian mapping}

At the time of writing, \texttt{Pyhami} provides several base coordinate systems,
including valence, Z-matrix, Jacobi, and Cartesian coordinates,
organized by molecular topology under \texttt{pyhami/coords/}.
Each topology is characterized by the number of atoms and its equivalence pattern
and is assigned a module name following a simple naming convention based on symbolic atom labels.
For example, \texttt{xyz} denotes a  triatomic molecule with three distinct atoms and
\texttt{xy2} one with two equivalent atoms. Within each module, coordinate system classes
are named according to their parameterization, with additional suffixes
distinguishing alternative definitions where needed, for example
\texttt{xy2.Valence} or \texttt{zxy3.ValenceSymTau}.

All coordinate systems share a common interface defined by the \texttt{CoordinateSystem} base class.
Each topology module introduces an intermediate abstract class that specifies the number of atoms, from which individual coordinate-system classes inherit.
These classes implement the \texttt{to\_cartesian} method, defining a differentiable mapping from $M$ internal vibrational coordinates $\boldsymbol\xi$ to the Cartesian coordinates of $N$ atoms.
The mapping may use an arbitrary origin, as the base class automatically shifts the resulting geometry to the center-of-mass frame.
Each coordinate system also specifies a reference body-fixed frame through the frame attribute, which determines the orientation of the Cartesian embedding.

\texttt{Pyhami} adopts a common unit convention with bond length expressed in \AA{}
and angular coordinates in radians. The units of individual coordinates are recorded in the \texttt{units} attribute of each coordinate system class. 

For example, the valence coordinates for a triatomic molecule XYZ with
central atom X are defined as follows:

\begin{minted}[breaklines, breakanywhere=true, breakautoindent=true,fontsize=\small, linenos, numbersep=7pt, xleftmargin=1em]{python}
from pyhami.coords.xyz import XYZ
import jax
import jax.numpy as jnp

class Valence(XYZ):

    units = ("angstrom", "angstrom", "radian")
    coordinate_names = ("r1", "r2", "alpha")
    atom_order = ("X", "Y", "Z")
    frame = "bisector"

    def to_cartesian(self, q: jax.Array) -> jax.Array:
        """q = (r1, r2, alpha) → Cartesian (3, 3)."""
        r1, r2, a = q
        cart = jnp.array(
            [
                [0.0, 0.0, 0.0],
                [r1 * jnp.cos(a / 2), 0.0,  r1 * jnp.sin(a / 2)],
                [r2 * jnp.cos(a / 2), 0.0, -r2 * jnp.sin(a / 2)],
            ],
            dtype=jnp.float64,
        )
        return cart
\end{minted}

Here \texttt{XYZ} is the topology-specific abstract base class defined in the \texttt{xyz} module.
The attributes \texttt{coordinate\_names} and \texttt{atom\_order} record the names of the coordinates and the expected order of the atomic masses.
The resulting coordinate system is accessed as \texttt{xyz.Valence}.

For more general molecular geometries, \texttt{Pyhami} also provides a generic \texttt{ZMatrix} class (\texttt{pyhami.coords.generic}) which constructs the Cartesian mapping from a user-supplied Z-matrix connectivity table.
Users can therefore introduce new coordinate systems either through a Z-matrix specification or by implementing a custom \texttt{to\_cartesian} method in a subclass of \texttt{CoordinateSystem} or a topology-specific base class.

A list of
currently implemented coordinate systems is provided in Table~\ref{tab:coords}.
Molecule-specific modules in \texttt{pyhami/molecules/<mol>/coords/} expose the
coordinate systems used by the corresponding PESs and DMSs. For H$_2$S, for example,
\texttt{from pyhami.molecules.h2s.coords import Valence} imports
\texttt{xy2.Valence} implementation.
This organization separates general coordinate parameterizations from their molecule-specific use and provides a consistent interface for evaluating molecular surfaces.

\subsection{Frame embedding}

The Cartesian mapping also determines the body-fixed frame.
In addition to the body-fixed frames defined by the individual core coordinate systems,
\texttt{Pyhami} provides alternative embeddings through frame wrappers. These wrappers implement the
\texttt{CoordinateSystem} interface.
They rotate the
Cartesian geometry produced by an existing coordinate system. The available frames include \texttt{Eckart}, which imposes the Eckart
conditions with respect to a reference (equilibrium) geometry using either the $\exp(-\kappa)$
method~\cite{Yachmenev:JCP143:014105} or the quaternion-based
method~\cite{Krasnoshchekov:JCP140:154104}, and \texttt{PAS}, which aligns the
molecular axes with the principal axes system of inertia.
For example, the bisector frame of \texttt{xy2.Valence} can be replaced by an Eckart frame as follows:

\begin{minted}[breaklines, breakanywhere=true, breakautoindent=true,fontsize=\small, linenos, numbersep=7pt, xleftmargin=1em]{python}
import jax, jax.numpy as jnp
from pyhami.masses import molecular_masses, Atom
from pyhami.coords import xy2
from pyhami.core.frames import Eckart

masses = molecular_masses([Atom.S, Atom.H, Atom.H])
q_eq   = jnp.array([1.3358, 1.3358, 1.6104])  # reference geometry: r1, r2 [Ang], alpha [rad]

base   = xy2.Valence(masses)
coords = Eckart(base, q_eq)   
\end{minted}

\begin{table*}[t]
\caption{\label{tab:coords}Base coordinate systems implemented in
\texttt{Pyhami} at the time of writing. Each module \texttt{pyhami/coords/<module>.py}
collects the coordinate systems of one molecular topology, named in
spectroscopic notation. X denotes the central atom (or central
pair; for \texttt{xyz.Jacobi}, the atom outside the YZ diatomic), Y equivalent atoms, and Z a distinct atom. The
\texttt{generic} module holds the classes that do not depend on the topology. Bond lengths are in \AA{}
and angles in radians.}
\centering
\footnotesize
\setlength{\tabcolsep}{10pt}
\begin{tabular}{@{}llll@{}}
\toprule
Module & Class & Description & Molecules \\
\midrule
\texttt{xyz}     & \texttt{Valence}         & bond lengths $r_1$, $r_2$; bond angle $\alpha$ & OCS \\
\texttt{xyz}     & \texttt{Jacobi}          & Jacobi coordinates $r$, $R$, $\gamma$ of X + YZ & HCN \\
\texttt{xy2}     & \texttt{Valence}         & bond lengths $r_1$, $r_2$; bond angle $\alpha$ & H$_2$O, H$_2$S \\
\texttt{x2y2}    & \texttt{Valence}         & three bond lengths; two bond angles; dihedral $\tau$ & H$_2$O$_2$ \\
\texttt{zxy2}    & \texttt{Valence}         & three bond lengths; two bond angles; dihedral $\tau$ & H$_2$CO \\
\texttt{xy3}     & \texttt{ValenceUmbrella} & three bond lengths; two symmetrized bends; umbrella angle $\tau$ & NH$_3$ \\
\texttt{zxy3}    & \texttt{ValenceSymTau}   & four bond lengths; three bond angles; two symmetrized dihedrals & CH$_3$F \\
\texttt{generic} & \texttt{Cartesian}       & $3N$ Cartesian coordinates & HCOOH \\
\texttt{generic} & \texttt{ZMatrix}         & defined by a user-supplied Z-matrix & any \\
\bottomrule
\end{tabular}
\end{table*}

\subsection{Automatic construction of the KEO}

The \texttt{KEO} class constructs the $G$-matrix and
the pseudopotential directly from a \texttt{CoordinateSystem} instance using only
JAX AD.  
Given a Cartesian mapping $\mathbf{r}=\mathbf{f}(\boldsymbol{\xi})$,
the
$t$-vectors~\eqref{eq:t_vector1} are obtained
from a single forward-mode Jacobian evaluation,
$\partial r_{i\alpha}/\partial\xi_\lambda = \texttt{jax.jacfwd}(\texttt{coords})(\boldsymbol{\xi})$.
The rotational and translational $t$-vectors (\eqref{eq:t_vector2} and \eqref{eq:t_vector3}) are then constructed
analytically and combined with the vibrational derivatives to form a covariant metric tensor $g_{\lambda\mu}$~\eqref{eq:metric_tensor}.  Its inversion gives the $G$-matrix~\eqref{eq:G}, which is converted to spectroscopic units of cm$^{-1}$.

The pseudopotential $U$~\eqref{eq:U} requires first and second derivatives of the metric determinant and the $G$-matrix elements.
These are evaluated by composing JAX differentiation operations.
Denoting the metric determinant by $d(\boldsymbol\xi)$, the required derivatives are obtained as
\texttt{jax.grad} and \texttt{jax.jacfwd} calls
\begin{align*}
  \nabla d &= \texttt{jax.grad}(\texttt{Detgmat})(\boldsymbol{\xi}), \\
  \nabla^2 d &= \texttt{jax.jacfwd}(\texttt{jax.grad}(\texttt{Detgmat}))(\boldsymbol{\xi}), \\
  \partial_\nu G_{\lambda\mu} &= \texttt{jax.jacfwd}(\texttt{Gmat})(\boldsymbol{\xi}).
\end{align*}
Since JAX can differentiate through these operations, the $G$-matrix and the pseudopotential remain differentiable with respect to the internal coordinates.

The public interface provides the methods \texttt{gmat}, \texttt{Gmat}, \texttt{Detgmat} and
\texttt{pseudo}, which evaluate the covariant metric tensor $g_{\lambda\mu}$, the
contravariant metric tensor ($G$-matrix) $G_{\lambda\mu}=[g^{-1}]_{\lambda\mu}$,
the determinant $d=\det g$, and the pseudopotential $U$, respectively.  The \texttt{Gmat} method returns the full $(M+6)\times(M+6)$ matrix, whose
leading $M\times M$ block corresponds to the vibrational motion, while the remaining blocks describe rotational, translational, and coupling terms. The following snippet
evaluates the $G$-matrix and pseudopotential of formaldehyde using valence coordinates.

\begin{minted}[breaklines, breakanywhere=true, breakautoindent=true,fontsize=\small, linenos, numbersep=7pt, xleftmargin=1em]{python}
import jax, jax.numpy as jnp
from pyhami.masses import molecular_masses, Atom
from pyhami.molecules.h2co.coords import Valence
from pyhami.core.keo import KEO

masses = molecular_masses([Atom.C, Atom.O, Atom.H, Atom.H])  # order [X, Z, Y1, Y2]
keo    = KEO(Valence(masses))

# r_CO, r_CH1, r_CH2 [Ang]; O-C-H1, O-C-H2 [rad]; H-C-H dihedral about C-O [rad]
q = jnp.array([1.2033, 1.1005, 1.1005, 2.1263, 2.1263, jnp.pi])

G = jax.jit(keo.Gmat)(q)    # (12, 12) matrix; vibrational block G[:6, :6]
U = jax.jit(keo.pseudo)(q)  # pseudopotential in cm^-1
\end{minted}

The general construction requires no molecule-specific analytical expressions for the KEO.
Nevertheless, \texttt{Pyhami} allows users to override the automatic construction of KEOs when specialized treatments are advantageous or necessary, for example,
to handle singularities~\cite{Yachmenev:arXiv2612:28955}. The \texttt{JacobiKEO} implementation provides an example of such a specialized formulation.

\subsection{PESs and DMSs}
\texttt{Pyhami} makes existing Fortran PESs and DMSs differentiable in JAX, so
that they can be used for coordinate optimization without changing their source
code.

The package provides a unified interface for PESs and DMSs
through a coordinate-aware base class
\texttt{\_CoordSurface}. Both surface types share the same
code for handling coordinate conventions, units, and compatibility checks, and differ only in their
output.
The PES returns a scalar energy, whereas the DMS returns a three-component dipole vector.

Implementations of PESs are located at
\texttt{pyhami/molecules/<mol>/pes/}.  Each PES declares the coordinate system
class in which it is defined. Upon initialization, \texttt{Pyhami} checks that
the supplied coordinate system is of this class. The coordinate system may also
use an alternative body-fixed frame or be composed with a coordinate
transformation. This check guarantees that the surface receives coordinates in
the expected convention. All PESs return
energies in \invcm.

\texttt{Pyhami} supports two complementary approaches for implementing molecular surfaces: as
native Python functions using JAX operations or as compiled Fortran routines.
Since \texttt{Enzyme} operates on LLVM IR, the second approach applies in principle
to C and C\texttt{++} code, although all compiled surfaces currently included in
\texttt{Pyhami} are written in Fortran.

\subsubsection{JAX-native surfaces}
PESs implemented directly in Python using JAX operations can be differentiated, vectorized, and compiled by JAX.
We illustrate this for H$_2$S. The JAX-native PES is provided in
\texttt{pyhami/molecules/h2s/pes/azzam.py}. The file defines the function \texttt{poten(q)}, which implements the PES using JAX operations, and the class \texttt{Azzam}, which connects this function to \texttt{Pyhami}.
\begin{minted}[breaklines, breakanywhere=true, breakautoindent=true,fontsize=\small, linenos, numbersep=7pt, xleftmargin=1em]{python}
class Azzam(PES):
    _coord_system_type = xy2.Valence

    def __call__(self, q: jax.Array) -> jax.Array:
        return poten(q)
\end{minted}
where \texttt{q} is the array of internal coordinates in \AA{} and radians.
The attribute \texttt{\_coord\_system\_type} specifies the coordinate system in which the PES is defined.
The method \texttt{\_\_call\_\_} returns the energy in cm$^{-1}$.
If the original PES uses other units for the coordinates or the energy, \texttt{\_\_call\_\_} performs the necessary conversions.
For example, the HCN surface of Van Mourik \etal~\cite{Mourik:JCP115:3706} uses distances in bohr and the cosine of the Jacobi angle.

Since \texttt{poten} consists of JAX operations only, the gradient and
Hessian of the potential with respect to the internal coordinates are obtained
directly by AD,
\begin{align*}
  \nabla V &= \texttt{jax.grad}(\texttt{pes})(\boldsymbol{\xi}), \\
  \nabla^2 V &= \texttt{jax.hessian}(\texttt{pes})(\boldsymbol{\xi}).
\end{align*}
Evaluation on a grid of geometries is vectorized with \texttt{jax.vmap} and
compiled with \texttt{jax.jit}.

\subsubsection{Fortran surfaces via Enzyme and the XLA FFI}

Many high-accuracy surfaces are implemented in Fortran.
JAX differentiates only functions composed of its own primitive operations and
therefore cannot differentiate compiled Fortran code.
Such surfaces can be reimplemented in JAX, but each reimplementation must be
validated against the original code, and data-dependent branches and iterative
procedures must be rewritten in forms compatible with JIT compilation and
vectorization.
\texttt{Pyhami} instead provides a general procedure for making the original
Fortran surfaces differentiable and usable from JAX.

We illustrate this procedure for H$_2$S. A Fortran PES is provided in
\texttt{pyhami/molecules/h2s/pes/azzam.f90}. The file
defines the subroutine \texttt{poten(x, f)}, which accepts a coordinate array \texttt{x} in
\AA{} and radians and returns the energy \texttt{f} in cm$^{-1}$.

\begin{minted}[breaklines, breakanywhere=true, breakautoindent=true,fontsize=\small, linenos, numbersep=7pt, xleftmargin=1em]{fortran}
subroutine poten(x, f)
   implicit none
   double precision, intent(in)  :: x(3)
   double precision, intent(out) :: f
   call poten_azzam(f, x(1), x(2), x(3))
end subroutine poten
\end{minted}
where \texttt{poten\_azzam} is the original Fortran routine implementing the PES.

When \texttt{Pyhami} is built, \texttt{flang-new} compiles the Fortran source into LLVM
IR, an intermediate language between source code and
machine code. \texttt{Enzyme} then generates the
gradient of \texttt{poten} directly from this IR.
Finally, the code is compiled into a shared library for the target platform,
\texttt{libpes\_ffi\_h2s\_azzam}, which contains both the PES and its gradient.

The shared library is connected to JAX by the class \texttt{AzzamFortran}
(\texttt{pyhami/molecules/h2s/pes/azzam\_ffi.py}).
\begin{minted}[breaklines, breakanywhere=true, breakautoindent=true,fontsize=\small, linenos, numbersep=7pt, xleftmargin=1em]{python}
class AzzamFortran(FortranPES):
    _coord_system_type = xy2.Valence

    def __init__(self, coord_system: xy2.Valence) -> None:
        super().__init__(coord_system, lib_path=_LIBPATH, dof=_DOF)
\end{minted}
where \texttt{\_LIBPATH} denotes the location of the shared library and \texttt{\_DOF} the number of coordinates (three for H$_2$S).
The attribute \texttt{\_coord\_system\_type} specifies the coordinate system in which the PES is defined.
The base class \texttt{FortranPES} registers the energy and gradient routines of the shared library with XLA through the XLA FFI.
Since JAX cannot differentiate the precompiled routines, \texttt{FortranPES}
defines a custom differentiation rule (\texttt{jax.custom\_vjp}), which supplies
the \texttt{Enzyme}-generated gradient to JAX whenever JAX requires the derivative of
the PES.
When \texttt{jax.vmap} is applied, the entire batch of geometries is passed to the shared library in a single call, and the geometries are evaluated sequentially in a loop in compiled code.
The consequences of this for the computational cost are discussed in \autoref{sec:validation}.

As a result, \texttt{AzzamFortran} can be used with \texttt{jax.jit},
\texttt{jax.grad}, and \texttt{jax.vmap} in the same way as the JAX-native class
\texttt{Azzam}. The following example evaluates the energy and the gradient with both implementations.

\begin{minted}[breaklines, breakanywhere=true, breakautoindent=true,fontsize=\small, linenos, numbersep=7pt, xleftmargin=1em]{python}
import jax, jax.numpy as jnp
from pyhami.masses import molecular_masses, Atom
from pyhami.molecules.h2s.coords import Valence
from pyhami.molecules.h2s.pes import Azzam, AzzamFortran

coords      = Valence(molecular_masses([Atom.S, Atom.H, Atom.H]))
pes         = Azzam(coords)
pes_fortran = AzzamFortran(coords)

q = jnp.array([1.3358, 1.3358, 1.6104])  # r1, r2 [Angstrom], alpha [rad]

energy         = pes(q)
energy_fortran = pes_fortran(q)

grad           = jax.grad(pes)(q)
grad_fortran   = jax.grad(pes_fortran)(q)

hess           = jax.hessian(pes)(q)     # JAX-native implementation only
\end{minted}

Both implementations return energies in cm$^{-1}$ and gradients with respect to the supplied internal coordinates.
Higher-order derivatives, such as those computed by \texttt{jax.hessian}, are currently not available for Fortran surfaces, since the custom differentiation rule provides only first derivatives.

The procedure described above is automated for all Fortran surfaces in \texttt{Pyhami} by the script \texttt{build\_all.sh}.
The script locates every Fortran source in the directories \texttt{pyhami/molecules/<mol>/pes/} and builds a shared library for each surface.
To this end, each Fortran source is compiled together with the file \texttt{bridge/enzyme\_bridge.c}, written in C, which contains the instruction for \texttt{Enzyme} to generate the gradient and the loop over a batch of geometries.
The file \texttt{bridge/ffi\_bridge.cpp}, written in C\texttt{++}, connects these routines to XLA.
Both files are the same for all surfaces.
This requires that every surface defines a subroutine \texttt{poten(x, f)}, which accepts the array \texttt{x} of internal coordinates in \AA{} and radians and returns the energy \texttt{f} in cm$^{-1}$ as a double-precision scalar.
Adding a new Fortran surface therefore requires only its source file and a
Python class analogous to \texttt{AzzamFortran}.

\subsubsection{Dipole moment surfaces}
DMSs follow the same design as PESs.  The abstract base class \texttt{DipoleSurface}
inherits the coordinate compatibility checks and unit handling from
\texttt{\_CoordSurface} and defines  its own vector-valued output.  Its \texttt{\_\_call\_\_} method returns three Cartesian components of the molecular dipole moment, expressed in Debye in the body-fixed frame of the coordinate system.

Unlike the scalar potential energy, the dipole moment depends on the orientation
of the body-fixed frame.
As for PESs, each DMS declares the coordinate system class in which it is defined.
This class also defines a default body-fixed frame through its map
$\mathbf{f}_0$ from the internal coordinates to the Cartesian geometry.
The DMS is assumed to return the dipole in this default frame.
If the coordinate system uses an alternative frame, such as an Eckart frame, with
the map $\mathbf{f}$, the Cartesian geometries in the two frames are related by a
rotation matrix $R(\boldsymbol{\xi})$, that is,
$\mathbf{f}(\boldsymbol{\xi})=R(\boldsymbol{\xi})\,\mathbf{f}_0(\boldsymbol{\xi})$.
The \texttt{\_\_call\_\_} method detects the alternative frame and returns the
rotated dipole $R(\boldsymbol{\xi})\,\boldsymbol{\mu}(\boldsymbol{\xi})$, where
$\boldsymbol{\mu}(\boldsymbol{\xi})$ is the dipole in the default frame.

For example, the dipole of H$_2$S is evaluated in the default bisector frame and in an Eckart frame as follows:

\begin{minted}[breaklines, breakanywhere=true, breakautoindent=true,fontsize=\small, linenos, numbersep=7pt, xleftmargin=1em]{python}
import jax.numpy as jnp
from pyhami.masses import molecular_masses, Atom
from pyhami.molecules.h2s.coords import Valence
from pyhami.molecules.h2s.dms import Azzam
from pyhami.core.frames import Eckart

coords = Valence(molecular_masses([Atom.S, Atom.H, Atom.H]))
q_eq   = jnp.array([1.3358, 1.3358, 1.6104])  # reference geometry: r1, r2 [Angstrom], alpha [rad]

dms        = Azzam(coords)                # default (bisector) frame
dms_eckart = Azzam(Eckart(coords, q_eq))  # Eckart frame

q = jnp.array([1.40, 1.30, 1.65])  # r1, r2 [Angstrom], alpha [rad]
mu        = dms(q)         # dipole in Debye, bisector frame
mu_eckart = dms_eckart(q)  # dipole in Debye, Eckart frame
\end{minted}

For JAX-native DMSs, derivatives with respect to the internal coordinates are obtained
through the Jacobian
$\partial\boldsymbol{\mu}/\partial\boldsymbol{\xi}$, which can be evaluated using
\texttt{jax.jacfwd} or \texttt{jax.jacrev}. As with PESs, \texttt{jax.vmap} enables batched evaluations over molecular geometries.

Fortran DMSs are supported in the same way as Fortran PESs, through the base class \texttt{FortranDipoleSurface}.
The shared library contains the routine for the dipole vector, with shape $(3,)$, and its \texttt{Enzyme}-generated Jacobian, with shape $(3, M)$.
Fortran DMSs can therefore be used in the same framework as JAX-native surfaces, with access to first-order derivatives.

\subsection{Coordinate transformations}
\texttt{Pyhami} supports the evaluation of KEOs, PESs, and DMSs in transformed
vibrational coordinates, such as coordinates optimized using normalizing flows~\cite{Saleh:JCTC21:5221,Vogt:JCP163:15, Vogt_JCTC22_2026, Yachmenev_JCP165_2026, Yachmenev_JCP165_2026_2}. Coordinate transformations are implemented through the
\texttt{CoordinateTransformation} abstraction, which defines an invertible
parameterized mapping $\tilde{\boldsymbol{\xi}} = \mathbf{h}(\boldsymbol{\xi})$.
Its subclasses implement the \texttt{forward} and \texttt{inverse} methods, while
\texttt{TransformedCoordinateSystem} class composes the transformation with an existing coordinate
system. If $\mathbf{r}=f(\boldsymbol{\xi})$ is the Cartesian mapping of the original coordinates, the transformed system is defined by $\mathbf{r} =
\mathbf{f}\!\left(\mathbf{h}^{-1}(\tilde{\boldsymbol{\xi}})\right)$.  Since
JAX differentiates through this composition,
the $G$-matrix and the pseudopotential are constructed directly in the transformed coordinates
$\tilde{\boldsymbol{\xi}}$ without explicitly implementing the transformation Jacobians.
PESs and DMSs can likewise be evaluated in the new coordinates without modifying their underlying implementations.
The same interface therefore supports both conventional coordinate changes and trainable transformations.

\texttt{Pyhami} provides two types of parameterized transformations.  \texttt{LinearTransformation} implements a
diagonal bijection $\tilde{\xi}_\lambda = (\xi_\lambda - b_\lambda)/a_\lambda$,
where $b_\lambda$ shifts the origin to a reference geometry and
$a_\lambda$ rescales the coordinates, typically making them dimensionless. For the transformations supplied with the package, the shifts $b_\lambda$ and
scaling factors $a_\lambda$ were determined once in advance and are stored as
fixed parameters in the corresponding molecule modules.
The shifts correspond to the equilibrium geometry obtained by minimizing the PES,
and the scaling factors are obtained from a one-dimensional harmonic
approximation along each coordinate as
$a_\lambda = \left(G_{\lambda\lambda}/2F_{\lambda\lambda}\right)^{1/4}$, where
$F_{\lambda\lambda}=\partial^2 V/\partial\xi_\lambda^2$ and $G_{\lambda\lambda}$
are the diagonal elements of the Hessian of the PES and of the $G$-matrix,
respectively, both evaluated at the equilibrium geometry.
Users can supply their own values of $a_\lambda$ and $b_\lambda$ when constructing
the transformation.
More flexible nonlinear transformations are supported through \texttt{IResNetTransformation}, which implements trainable invertible residual neural networks (iResNets)~\cite{Saleh:JCTC21:5221}.

The transformations provided in \texttt{Pyhami} can be used as they are or as a
starting point for further optimization.
The keyword argument \texttt{trainable} of the transformation constructor selects
between these two uses.
With \texttt{trainable=False}, the parameters of the transformation are fixed.
With \texttt{trainable=True}, they can be differentiated using \texttt{jax.grad}
and updated using optimizers such as \texttt{optax}~\cite{deepmind2020jax}.
In both cases, the parameters are stored in the coordinate system object, so the
KEO and the molecular surfaces are used in the same way and require no additional
arguments.

\texttt{Pyhami} includes several preconfigured transformations. 
Diagonal
linear maps for H$_2$S and H$_2$CO are distributed directly with the package,
including additional H$_2$S shifts and scaling factors that were optimized
using the lowest 100 vibrational levels~\cite{Saleh:JCTC21:5221}. Pretrained iResNet transformations for
H$_2$S, H$_2$CO and HCN~\cite{Saleh:JCTC21:5221} share a common network
architecture implemented in \texttt{Pyhami}. Their configurations and trained parameters are
stored in public repositories on the Hugging Face Hub.
Each model is pinned to a fixed
repository revision to ensure reproducibility. The model is downloaded automatically upon first use, and subsequently loaded from the local
cache.

In addition to these parameterized transformations, \texttt{Pyhami}
provides the \texttt{CoordinateChange} class, a subclass of \texttt{CoordinateTransformation}, for converting
between existing coordinate systems.
This is particularly useful when a PES is defined in one coordinate system $\boldsymbol{\xi}$ but must be evaluated in another $\boldsymbol{\eta}$.
Let $\mathbf{f}$ and $\mathbf{p}$ denote the maps from the internal coordinates
$\boldsymbol{\xi}$ and $\boldsymbol{\eta}$, respectively, to the Cartesian
coordinates of the same molecule. Here $\mathbf{p}^{-1}$ denotes the map that
assigns internal coordinates to a Cartesian geometry. It is invariant under
rigid translations and rotations and is assumed single-valued in the region of
interest. The coordinate transformation from $\boldsymbol{\xi}$ to
$\boldsymbol{\eta}$ is then
$\boldsymbol{\eta}=\mathbf{h}(\boldsymbol{\xi})$ with
$\mathbf{h}=\mathbf{p}^{-1}\circ\mathbf{f}$, and its inverse is
$\mathbf{h}^{-1}=\mathbf{f}^{-1}\circ\mathbf{p}$.
A PES $V$ defined in $\boldsymbol{\xi}$ is therefore expressed in
$\boldsymbol{\eta}$ as $\tilde V(\boldsymbol{\eta})=V(\mathbf{h}^{-1}(\boldsymbol{\eta}))$.
The class \texttt{CoordinateChange} implements $\mathbf{h}$ and
$\mathbf{h}^{-1}$, and \texttt{TransformedCoordinateSystem} composes the
original coordinate system with $\mathbf{h}^{-1}$ to provide a coordinate system
in $\boldsymbol{\eta}$. The following example evaluates the PES of
HCN~\cite{Mourik:JCP115:3706}, originally defined in Jacobi coordinates
(\texttt{xyz.Jacobi}), in valence coordinates defined by a Z-matrix (\texttt{ZMatrix}).

\begin{minted}[breaklines, breakanywhere=true, breakautoindent=true,fontsize=\small, linenos, numbersep=7pt, xleftmargin=1em]{python}
import jax, jax.numpy as jnp
from pyhami.masses import molecular_masses, Atom
from pyhami.coords import xyz
from pyhami.coords.generic import ZMatrix
from pyhami.core.coords import TransformedCoordinateSystem, CoordinateChange
from pyhami.molecules.hcn.pes import VanMourik

masses = molecular_masses([Atom.H, Atom.C, Atom.N])
xi     = xyz.Jacobi(masses)                   # coordinates the PES was fitted in
eta    = ZMatrix(masses, [(), (0,), (1, 0)])  # r(C-H), r(N-C), angle N-C-H

coords = TransformedCoordinateSystem(xi, CoordinateChange(xi, eta))
pes    = VanMourik(coords)                    # PES now takes (r_CH, r_CN, angle)

q = jnp.array([1.066, 1.153, 2.6])  # r_CH [Ang], r_CN [Ang], angle [rad]
V = jax.jit(pes)(q)                 # cm^-1
\end{minted}

The same approach can be used to compute the KEO and DMS in transformed coordinates.
Such conversions require consistent atomic ordering and compatible Cartesian conventions,
as well as inverse Cartesian-to-internal mappings for both coordinate systems.

The following example constructs and evaluates the KEO and PES of H$_2$CO in
coordinates optimized by a pretrained iResNet transformation $\mathbf{h}$.
The methods \texttt{forward} and \texttt{inverse} of the loaded transformation
evaluate $\mathbf{h}$ and $\mathbf{h}^{-1}$, which map the valence coordinates
$\boldsymbol{\xi}$ to the optimized coordinates $\tilde{\boldsymbol{\xi}}$ and
vice versa. Composing the transformation with the valence coordinate system yields a
coordinate system in $\tilde{\boldsymbol{\xi}}$, whose Cartesian geometry is
$\mathbf{r}=\mathbf{f}(\mathbf{h}^{-1}(\tilde{\boldsymbol{\xi}}))$.
The KEO and PES are then constructed on this coordinate system through their
standard interfaces and evaluated at points $\tilde{\boldsymbol{\xi}}$.

\begin{minted}[breaklines, breakanywhere=true, breakautoindent=true,fontsize=\small, linenos, numbersep=7pt, xleftmargin=1em]{python}
import jax
import jax.numpy as jnp
from pyhami.masses import molecular_masses, Atom
from pyhami.core.coords import TransformedCoordinateSystem
from pyhami.core.keo import KEO
from pyhami.molecules.h2co.coords import Valence, H2COIResNetTransformation
from pyhami.molecules.h2co.pes import AlRefaie

# 1. The transformation on its own: a bijection xi <-> xi_tilde
transf   = H2COIResNetTransformation()  # trained flow, downloaded once
# r_CO, r_CH1, r_CH2 [Ang]; O-C-H1, O-C-H2 [rad]; H-C-H dihedral about C-O [rad]
xi       = jnp.array([1.2033, 1.1005, 1.1005, 2.1263, 2.1263, jnp.pi])
xi_tilde = transf.forward(xi)           # physical -> optimized

# 2. Compose it with the base coordinate system
masses = molecular_masses([Atom.C, Atom.O, Atom.H, Atom.H])
coords = TransformedCoordinateSystem(Valence(masses), transf)

# 3. Build KEO and PES on the composed object, evaluate in xi_tilde
keo = KEO(coords)
pes = AlRefaie(coords)                  # fitted in valence coordinates

G = jax.jit(keo.Gmat)(xi_tilde)[:6, :6]  # vibrational G-matrix
U = jax.jit(keo.pseudo)(xi_tilde)        # pseudo-potential, cm^-1
V = jax.jit(pes)(xi_tilde)               # potential, cm^-1
\end{minted}

Since the coordinate transformation acts only on the internal coordinates  and
does not explicitly depend on atomic masses, the same pretrained map can also be applied
to different isotopologues by changing the masses supplied to the base coordinate system.
This enables the reuse of optimized coordinates without retraining, although their performance is not necessarily preserved under isotopic substitution. If further optimization is desired, the pretrained transformation can serve as the starting point for parameter fine-tuning with
\texttt{trainable=True}~\cite{Vogt:JCP163:15}.

At the time of writing,
\texttt{Pyhami} provides PESs and DMSs for 9 molecules, summarized in Table~\ref{tab:inventory}, with their corresponding coordinate systems listed in Table~\ref{tab:coords}.
Four PESs
are implemented both in JAX and Fortran/\texttt{Enzyme},
four only in JAX, and one only with the Fortran/\texttt{Enzyme} backend. The package also includes six preconfigured coordinate
transformations, three of which are pretrained iResNet normalizing flows.
An up-to-date list of supported molecules, surfaces, and transformations, together with additional examples and tutorials, is maintained in the package documentation and GitHub repository.

\begin{table*}[t]
\caption{\label{tab:inventory}Molecules, PESs, DMSs, and
coordinate transformations available in \texttt{Pyhami} at the time of writing.
Backend implementations are indicated by J (JAX-native) and  F (Fortran interfaces with JAX through \texttt{Enzyme} and XLA FFI).}
\centering
\footnotesize
\begin{tabular}{@{}lllll@{}}
\toprule
Molecule & PES & Backend & DMS & Transformations \\
\midrule
CH$_3$F    & \textcite{Owens:PCCP21:3496}          & J, F & ---                          & --- \\
H$_2$CO    & \textcite{AlRefaie:MNRAS448:1704}     & J    & ---                          & linear, iResNet~\cite{Saleh:JCTC21:5221} \\
H$_2$O     & \textcite{Conway:AtmsChemPhys20:10015} & J   & ---                          & --- \\
H$_2$O$_2$ & \textcite{Polyansky:JPCA117:32}       & J    & ---                          & --- \\
H$_2$S     & \textcite{Azzam:MNRAS460:4063}        & J, F & \textcite{Azzam:JQSRT161:41} & linear, linear (optimized), iResNet~\cite{Saleh:JCTC21:5221} \\
HCN        & \textcite{Mourik:JCP115:3706}   & J, F & ---                          & iResNet~\cite{Saleh:JCTC21:5221} \\
HCOOH      & \textcite{Tew:JPCA120:49}    & F    & ---                          & --- \\
NH$_3$     & \textcite{Polyansky:JMS327:21} & J, F & ---                          & --- \\
OCS        & \textcite{Owens:PCCP26:17684}  & J    & \textcite{Owens:MNRAS530:4004} & --- \\
\bottomrule
\end{tabular}
\end{table*}

\section{Validation and performance}\label{sec:validation}

We assess the numerical accuracy and computational performance of \texttt{Pyhami} through two comparisons.
First, we compare JAX-native implementations of PESs with their original Fortran counterparts interfaced through \texttt{Enzyme} and the XLA FFI.
Second, we compare the automatic construction of KEOs in optimized coordinates with an explicit implementation based on analytical chain rule transformations.
These benchmarks evaluate the trade-offs between computational efficiency and the flexibility provided by the differentiable framework of \texttt{Pyhami}.

Both comparisons are reproducible
using scripts provided in the \texttt{benchmarks/} directory of the repository.  Execution times are reported per geometry as medians over five
evaluations of a batched \texttt{jax.jit(jax.vmap(...))} function, following a warm-up call
to exclude JIT compilation.  Memory consumption is measured as the increase
of the peak resident set size during compilation and execution,
with each configuration evaluated in a separate process.  All calculations use double precision on the CPU backend.
The benchmarks were performed on an Apple M3 processor (8-core CPU) with 16~GB of memory, using Python~3.11, \texttt{pyhami}~0.0.5,
JAX/jaxlib~0.10.2 and NumPy~2.4.6.
The Fortran surfaces were compiled with \texttt{flang}~22.1.5 and
differentiated with \texttt{Enzyme}~0.0.261.

\subsection{JAX-native versus Fortran PESs}

Four PESs are available both as JAX-native implementations and as Fortran
routines differentiated by \texttt{Enzyme}: H$_2$S, HCN, NH$_3$
and CH$_3$F, see Table~\ref{tab:inventory}.  The benchmark script
\texttt{benchmarks/perf\_pes\_fortran\_vs\_jax.py} compares the energies and gradients
produced by both implementations at 2000 geometries sampled around a reference configuration.
It then measures the evaluation time per
geometry for energies and gradients over batches of 10\,000 geometries,
together with compilation time and memory consumption.
Table~\ref{tab:pesperf} collects the results.

\begin{table*}[t]
\caption{\label{tab:pesperf}Comparison of JAX-native (J) versus Fortran/\texttt{Enzyme} (F)
implementations of the same PESs.  $M$ denotes the number of
vibrational degrees of freedom.  Maximum absolute deviations in energies and gradients are evaluated over 2000 geometries, with gradient deviations expressed in cm$^{-1}$\AA$^{-1}$ or cm$^{-1}$rad$^{-1}$.  Evaluation times are reported per
geometry for batches of 10\,000, and compilation times include both energy and
gradient functions.  Results were obtained using \texttt{benchmarks/perf\_pes\_fortran\_vs\_jax.py}.}
\begin{ruledtabular}
\begin{tabular}{lccccccccccc}
 & & & & \multicolumn{2}{c}{energy ($\mu$s)} & \multicolumn{2}{c}{gradient ($\mu$s)}
 & \multicolumn{2}{c}{compilation (s)} & \multicolumn{2}{c}{memory (MB)} \\
\cline{5-6}\cline{7-8}\cline{9-10}\cline{11-12}
molecule & $M$ & max.\ $|\Delta V|$ (cm$^{-1}$) & max.\ $|\Delta\nabla V|$
 & J & F & J & F & J & F & J & F \\
\colrule
H$_2$S  & 3 & $4.5\times10^{-12}$ & $5.1\times10^{-11}$ & $0.02$  & $0.11$  & $0.09$   & $0.11$   & $1.2$  & $0.0$ & $95$   & $28$ \\
HCN     & 3 & $4.5\times10^{-9}$  & $8.7\times10^{-8}$  & $0.14$  & $0.84$  & $6.29$   & $6.69$   & $86.2$ & $0.1$ & $1776$ & $28$ \\
NH$_3$  & 6 & $1.3\times10^{-11}$ & $8.4\times10^{-11}$ & $0.17$  & $0.84$  & $0.63$   & $2.18$   & $6.1$  & $0.2$ & $744$  & $64$ \\
CH$_3$F & 9 & $7.7\times10^{-12}$ & $5.8\times10^{-11}$ & $39.85$ & $67.66$ & $451.54$ & $164.77$ & $7.7$  & $2.3$ & $4559$ & $3$  \\
\end{tabular}
\end{ruledtabular}
\end{table*}

The two implementations agree to round-off error.  Across the four molecules, the largest absolute energy deviations range from $4.5\times10^{-9}$ to $4.5\times10^{-12}$\,cm$^{-1}$, while the gradients exhibit similarly close agreement.
These results confirm that the derivatives generated by \texttt{Enzyme} reproduce those obtained from the corresponding JAX-native implementations.

The relative computational cost depends on whether the energies or gradients are evaluated.
For energy calculations, the JAX-native implementations are consistently faster by a factor ranging from $1.7$ for
CH$_3$F to $6.0$ for HCN. This difference arises from how the batch of geometries is evaluated.
For the Fortran surfaces, the batch is passed in a single call to a loop written in C, which evaluates the Fortran routine for one geometry after another.
For the JAX-native surfaces, XLA compiles the computation for the whole batch
and evaluates several geometries simultaneously, which reduces the time per
geometry. For gradient calculations, neither backend is
consistently faster.
JAX outperforms Fortran by factors of $1.2$ for H$_2$S and $3.5$ for NH$_3$, 
while both implementations are on par for HCN. For CH$_3$F, the \texttt{Enzyme} Fortran gradient is $2.7$ times faster.
Since \texttt{Enzyme} differentiates the compiled Fortran routine, it can yield the gradients at a computational cost comparable to or even lower than that of their JAX-native counterparts.

The largest differences
arise in compilation time and memory consumption.  Since the Fortran routines and their derivatives are compiled ahead of time, their JAX/XLA integration
requires at most $2.3$\,s of compilation and $64$\,MB of additional memory. In contrast, the JAX-native implementations require
up to $86$\,s to compile, with memory consumption ranging from $95$\,MB to $4.6$\,GB.  The two
most expensive cases have different origins.  The HCN surface generates
a large computational graph during JAX tracing, which takes long to compile.  The CH$_3$F surface,
represented by a 400-term expansion evaluated over all six symmetry operations, generates
large intermediate arrays when vectorized over 10\,000 geometries, leading to substantially higher memory consumption.

Overall, the Fortran/\texttt{Enzyme} backend provides a practical means of reusing existing high-accuracy PES implementations
without rewriting their numerical code. It delivers first-order derivatives with performance comparable to JAX-native implementations while substantially reducing JIT
compilation time and memory requirements.  JAX-native implementations remain advantageous for
large batches of energy evaluations, where XLA can exploit vectorization more effectively.

\subsection{Kinetic energy operator in optimized coordinates}

We next examine the computational cost of constructing the KEO in optimized coordinates using AD.
An invertible transformation $\tilde{\boldsymbol{\xi}} =
\mathbf{h}(\boldsymbol{\xi})$ defines a new coordinate system, in which the
$G$-matrix and the pseudopotential are obtained by differentiating the composed
Cartesian mapping $\mathbf{f}(\mathbf{h}^{-1}(\tilde{\boldsymbol{\xi}}))$, as
described by Eqs.~\eqref{eq:t_transformed} and \eqref{eq:metric_transformed}. An
alternative approach, employed in previous works~\cite{Saleh:JCTC21:5221,
Vogt:JCP163:15}, is to construct the transformed KEO explicitly using chain
rules. In the latter approach, each point is first mapped to the original
coordinates through
$\boldsymbol{\xi} = \mathbf{h}^{-1}(\tilde{\boldsymbol{\xi}})$, where the original $G$-matrix and the
pseudopotential are evaluated.
The vibrational $G$-matrix is then transformed according to
\begin{align*}
\tilde G &= \nabla\mathbf{h}\,G\,(\nabla\mathbf{h})^{\mathrm T}, \\
[\nabla\mathbf{h}]_{\lambda\mu} &= \partial\tilde{\xi}_\lambda/\partial\xi_\mu.
\end{align*}
The part of the $G$-matrix describing the rovibrational coupling, $G_\mathrm{rv}$, transforms as $\nabla\mathbf{h}\,G_{\mathrm{rv}}$, and the rotational part is unchanged, as follows from Eq.~\eqref{eq:metric_transformed}.

The transformed pseudopotential is incorporated through
additional terms involving the gradient of 
$\ln|\det\nabla\mathbf{h}|$, which originate from the transformation of the metric determinant, Eq.~\eqref{eq:det_transformed}.
The explicit approach thus requires evaluating the inverse coordinate transformation, the original $G$-matrix and pseudopotential, the transformation Jacobian, and the derivatives entering the transformed operator. 
In contrast, \texttt{Pyhami} constructs $\tilde G$ and $\tilde U$
directly from the composed coordinate system, without explicitly implementing these transformation formulas.

The benchmark script \texttt{benchmarks/perf\_keo\_ad\_vs\_manual.py} compares the two approaches for H$_2$S and H$_2$CO
using pretrained  iResNet coordinate transformations.
Both methods are evaluated for the complete set
of quantities required to construct the transformed vibrational KEO.  For the automatic method, these are $\tilde G$
and $\tilde U$.  For the explicit method, they include the inverse transformation, the original $G$ and $U$,
the Jacobian $\nabla\mathbf{h}$, the gradient of $\ln|\det\nabla\mathbf{h}|$, and the four tensors entering the transformed KEO expression.
Table~\ref{tab:keoperf} summarizes the results for batches of 2000 geometries.

\begin{table}[t]
\caption{\label{tab:keoperf}KEO in iResNet coordinates,
obtained automatically (AD) or by the chain rule (manual).  $M$ is the number of
vibrational degrees of freedom.  The deviation is the largest difference between
$\tilde G$ and $\nabla\mathbf{h}\,G\,(\nabla\mathbf{h})^{\mathrm T}$, relative to the largest element of $\tilde G$.
Times are given per geometry for a batch of 2000 geometries and are the median of five calls, each made after an initial call that triggers compilation. Produced by
\texttt{benchmarks/perf\_keo\_ad\_vs\_manual.py}.}
\begin{ruledtabular}
\begin{tabular}{lcccc}
 & \multicolumn{2}{c}{H$_2$S ($M=3$)} & \multicolumn{2}{c}{H$_2$CO ($M=6$)} \\
\cline{2-3}\cline{4-5}
 & AD & manual & AD & manual \\
\colrule
time ($\mu$s)       & $68.6$ & $37.8$ & $377.8$ & $81.8$ \\
compilation (s)     & $72.5$ & $8.7$  & $69.0$  & $8.0$  \\
memory (MB)         & $2414$ & $633$  & $2118$  & $945$  \\
max.\ rel.\ $|\Delta\tilde G|$ & \multicolumn{2}{c}{$1.0\times10^{-15}$}
                    & \multicolumn{2}{c}{$2.2\times10^{-15}$} \\
\end{tabular}
\end{ruledtabular}
\end{table}

Both methods yield numerically equivalent operators. The largest relative deviations
between the automatically constructed $\tilde G$ and the explicitly transformed $\nabla\mathbf{h}\,G\,(\nabla\mathbf{h})^{\mathrm T}$ are $1.0\times10^{-15}$ for H$_2$S and
$2.2\times10^{-15}$ for H$_2$CO, demonstrating agreement to machine precision.

The generality comes at an additional computational cost.
The automatic method is slower by factors of $1.8$ for H$_2$S and $4.6$ for H$_2$CO,
and requires $3.8$ and $2.2$ times more memory, respectively.  Compilation
takes about $70$\,s for both molecules, compared with about $8$\,s for the explicit
method.  The difference comes from the evaluation of the pseudopotential.  In the automatic
formulation, $\tilde U$ is obtained by differentiating the metric determinant $\tilde d$ in the transformed coordinates, introducing derivatives of the iResNet transformation up to third order.  The explicit formulation instead reuses the pseudopotential $U$ in the original
coordinates and requires derivatives of the transformation only up to second order through
$\nabla\ln|\det\nabla\mathbf{h}|$.
The resulting computational graphs are therefore substantially more complex in the automatic approach.
The memory consumption is dominated by the compilation and evaluation of these
higher-order derivatives rather than by the number of vibrational coordinates, explaining its comparable magnitude
for the two molecules.

The principal advantage of the automatic KEO construction is thus generality rather than computational speed. The explicit
method requires the transformation formulas to be derived and implemented for the chosen KEO representation,
and the resulting vibrational kinetic-energy matrix elements contain four
contributions instead of
the standard single term.  AD produces the standard $\tilde G$ and $\tilde U$ directly, allowing
existing rovibrational solvers to operate in the transformed coordinates without modification.
Furthermore, the same implementation applies to any differentiable coordinate transformations, eliminating the need for transformation-specific derivations and code.

Despite additional overhead, the absolute
evaluation times remain modest.  Based on the performance reported in Table~\ref{tab:keoperf}, evaluating the transformed KEO at $10^5$ geometries requires approximately $7$\,s for H$_2$S and $38$\,s for
H$_2$CO.

\section{Conclusions}

We have presented \texttt{Pyhami}, an open-source Python package for the automated
construction of differentiable rotational-vibrational Hamiltonians in arbitrary
coordinates. The KEO is constructed
directly from the coordinate mapping, with both the $G$-matrix and the
pseudopotential obtained through AD, eliminating the
need for analytical derivations when introducing new coordinate systems.
PESs and DMSs can be implemented natively in JAX or
integrated from existing Fortran and C++ libraries, with derivatives 
generated by \texttt{Enzyme} at the LLVM intermediate representation level.
This approach enables reuse of established molecular surfaces without rewriting their 
numerical implementations.
The resulting Hamiltonian is
an ordinary JAX function, supporting  just-in-time compilation, automatic batching, and differentiation, and can be readily integrated into JAX-based rotational-vibrational solvers.
Its outputs can also be passed to other Python frameworks, such as PyTorch, through the DLPack array-exchange standard, although propagating derivatives across frameworks requires custom gradient wrappers.

A central feature of \texttt{Pyhami} is that the Hamiltonian is differentiable not only with respect to the molecular coordinates but also with respect to the parameters of the coordinate transformation.
Rather than being fixed before the calculation, the coordinate system is defined by parameters that can be optimized for a chosen objective.
\texttt{Pyhami} thus provides a general framework for developing and investigating optimized coordinate representations without requiring specific derivations of the Hamiltonian.
A collection of pre-optimized coordinate systems, including pretrained normalizing flows, is
distributed alongside the package, enabling their direct use in spectroscopic calculations 
without additional training.

\texttt{Pyhami} is designed as an extensible, community-driven platform for molecular quantum dynamics and spectroscopy.
Its modular architecture makes implementation of new molecular surfaces,
coordinate systems, frame embeddings, and coordinate transformations straightforward, while automated tests and continuous integration
maintain consistency across implementations.
Documentation and examples support both practical applications and further development.
We welcome community contributions with the aim of making differentiable rotational-vibrational Hamiltonians a readily accessible tool in molecular spectroscopy.

\section*{Data availability}
The data supporting the findings of this study are available within the article and through the following repository: \url{https://github.com/robochimps/pyhami}.

\section*{Code availability}

The \texttt{Pyhami} package developed in this work is available at \url{https://github.com/robochimps/pyhami}. Pre-built binary wheels for Linux (x86\_64) and macOS (Apple Silicon) are
provided at the time of writing.

Parts of the \texttt{Pyhami} source code, workflows and documentation were written with the help of the AI coding
assistant Claude Code (Anthropic), using the model Claude Opus 5.5.
The tool was used to speed up implementation and debugging.
The authors reviewed all code produced with this tool.
The JAX-native PESs were checked against their original Fortran implementations, and the
automatically constructed KEOs were checked against an explicit implementation based on
analytical chain rule transformations (see Section~\ref{sec:validation}).
The authors take full responsibility for the code and the content of this article.

\section*{Acknowledgments}
The work of EV was supported by the European Union's Horizon Europe research and innovation programme under Marie Skłodowska-Curie grant agreement No. 101155136.
AY acknowledges financial support by the Deutsche Forschungsgemeinschaft (DFG) (project YA 610/5-1).

\section*{Author Declarations}

The authors have no conflicts to disclose.

\bibliography{literature}

\begin{thebibliography}{83}%
\makeatletter
\providecommand \@ifxundefined [1]{%
 \@ifx{#1\undefined}
}%
\providecommand \@ifnum [1]{%
 \ifnum #1\expandafter \@firstoftwo
 \else \expandafter \@secondoftwo
 \fi
}%
\providecommand \@ifx [1]{%
 \ifx #1\expandafter \@firstoftwo
 \else \expandafter \@secondoftwo
 \fi
}%
\providecommand \natexlab [1]{#1}%
\providecommand \enquote  [1]{``#1''}%
\providecommand \bibnamefont  [1]{#1}%
\providecommand \bibfnamefont [1]{#1}%
\providecommand \citenamefont [1]{#1}%
\providecommand \href@noop [0]{\@secondoftwo}%
\providecommand \href [0]{\begingroup \@sanitize@url \@href}%
\providecommand \@href[1]{\@@startlink{#1}\@@href}%
\providecommand \@@href[1]{\endgroup#1\@@endlink}%
\providecommand \@sanitize@url [0]{\catcode `\\12\catcode `\$12\catcode `\&12\catcode `\#12\catcode `\^12\catcode `\_12\catcode `\%12\relax}%
\providecommand \@@startlink[1]{}%
\providecommand \@@endlink[0]{}%
\providecommand \url  [0]{\begingroup\@sanitize@url \@url }%
\providecommand \@url [1]{\endgroup\@href {#1}{\urlprefix }}%
\providecommand \urlprefix  [0]{URL }%
\providecommand \Eprint [0]{\href }%
\providecommand \doibase [0]{https://doi.org/}%
\providecommand \selectlanguage [0]{\@gobble}%
\providecommand \bibinfo  [0]{\@secondoftwo}%
\providecommand \bibfield  [0]{\@secondoftwo}%
\providecommand \translation [1]{[#1]}%
\providecommand \BibitemOpen [0]{}%
\providecommand \bibitemStop [0]{}%
\providecommand \bibitemNoStop [0]{.\EOS\space}%
\providecommand \EOS [0]{\spacefactor3000\relax}%
\providecommand \BibitemShut  [1]{\csname bibitem#1\endcsname}%
\let\auto@bib@innerbib\@empty
\bibitem [{\citenamefont {Rey}\ \emph {et~al.}(2023)\citenamefont {Rey}, \citenamefont {Viglaska}, \citenamefont {Egorov},\ and\ \citenamefont {Nikitin}}]{Rey_JCP159_2023}%
  \BibitemOpen
  \bibfield  {author} {\bibinfo {author} {\bibfnamefont {M.}~\bibnamefont {Rey}}, \bibinfo {author} {\bibfnamefont {D.}~\bibnamefont {Viglaska}}, \bibinfo {author} {\bibfnamefont {O.}~\bibnamefont {Egorov}},\ and\ \bibinfo {author} {\bibfnamefont {A.~V.}\ \bibnamefont {Nikitin}},\ }\bibfield  {title} {\bibinfo {title} {A numerical-tensorial ``hybrid'' nuclear motion hamiltonian and dipole moment operator for spectra calculation of polyatomic nonrigid molecules},\ }\href {https://doi.org/10.1063/5.0166657} {\bibfield  {journal} {\bibinfo  {journal} {J. Chem. Phys.}\ }\textbf {\bibinfo {volume} {159}},\ \bibinfo {pages} {114103} (\bibinfo {year} {2023})}\BibitemShut {NoStop}%
\bibitem [{\citenamefont {Schr\"{o}der}\ and\ \citenamefont {Rauhut}(2022)}]{Schroeder_VibDynMol_2022}%
  \BibitemOpen
  \bibfield  {author} {\bibinfo {author} {\bibfnamefont {B.}~\bibnamefont {Schr\"{o}der}}\ and\ \bibinfo {author} {\bibfnamefont {G.}~\bibnamefont {Rauhut}},\ }\bibinfo {title} {Vibrational configuration interaction theory},\ in\ \href {https://doi.org/10.1142/9789811237911_0001} {\emph {\bibinfo {booktitle} {Vibrational Dynamics of Molecules}}}\ (\bibinfo  {publisher} {WORLD SCIENTIFIC},\ \bibinfo {year} {2022})\ pp.\ \bibinfo {pages} {1--40}\BibitemShut {NoStop}%
\bibitem [{\citenamefont {Worth}(2020)}]{Worth_CompPhysComm248_2020}%
  \BibitemOpen
  \bibfield  {author} {\bibinfo {author} {\bibfnamefont {G.}~\bibnamefont {Worth}},\ }\bibfield  {title} {\bibinfo {title} {Quantics: A general purpose package for quantum molecular dynamics simulations},\ }\href {https://doi.org/10.1016/j.cpc.2019.107040} {\bibfield  {journal} {\bibinfo  {journal} {Comput. Phys. Commun.}\ }\textbf {\bibinfo {volume} {248}},\ \bibinfo {pages} {107040} (\bibinfo {year} {2020})}\BibitemShut {NoStop}%
\bibitem [{\citenamefont {Erfort}\ \emph {et~al.}(2020)\citenamefont {Erfort}, \citenamefont {Tsch\"{o}pe},\ and\ \citenamefont {Rauhut}}]{Erfort_JCP152_2020}%
  \BibitemOpen
  \bibfield  {author} {\bibinfo {author} {\bibfnamefont {S.}~\bibnamefont {Erfort}}, \bibinfo {author} {\bibfnamefont {M.}~\bibnamefont {Tsch\"{o}pe}},\ and\ \bibinfo {author} {\bibfnamefont {G.}~\bibnamefont {Rauhut}},\ }\bibfield  {title} {\bibinfo {title} {Toward a fully automated calculation of rovibrational infrared intensities for semi-rigid polyatomic molecules},\ }\href {https://doi.org/10.1063/5.0011832} {\bibfield  {journal} {\bibinfo  {journal} {J. Chem. Phys.}\ }\textbf {\bibinfo {volume} {152}},\ \bibinfo {pages} {244104} (\bibinfo {year} {2020})}\BibitemShut {NoStop}%
\bibitem [{\citenamefont {Yurchenko}\ \emph {et~al.}(2007)\citenamefont {Yurchenko}, \citenamefont {Thiel},\ and\ \citenamefont {Jensen}}]{Yurchenko:JMS245:126}%
  \BibitemOpen
  \bibfield  {author} {\bibinfo {author} {\bibfnamefont {S.~N.}\ \bibnamefont {Yurchenko}}, \bibinfo {author} {\bibfnamefont {W.}~\bibnamefont {Thiel}},\ and\ \bibinfo {author} {\bibfnamefont {P.}~\bibnamefont {Jensen}},\ }\bibfield  {title} {\bibinfo {title} {Theoretical {ROVibrational} {E}nergies ({TROVE}): {A} robust numerical approach to the calculation of rovibrational energies for polyatomic molecules},\ }\href {https://doi.org/10.1016/j.jms.2007.07.009} {\bibfield  {journal} {\bibinfo  {journal} {J. Mol. Spectrosc.}\ }\textbf {\bibinfo {volume} {245}},\ \bibinfo {pages} {126} (\bibinfo {year} {2007})}\BibitemShut {NoStop}%
\bibitem [{\citenamefont {M{\'{a}}tyus}\ \emph {et~al.}(2009)\citenamefont {M{\'{a}}tyus}, \citenamefont {Czak{\'{o}}},\ and\ \citenamefont {Cs{\'{a}}sz{\'{a}}r}}]{Matyus:JCP130:134112}%
  \BibitemOpen
  \bibfield  {author} {\bibinfo {author} {\bibfnamefont {E.}~\bibnamefont {M{\'{a}}tyus}}, \bibinfo {author} {\bibfnamefont {G.}~\bibnamefont {Czak{\'{o}}}},\ and\ \bibinfo {author} {\bibfnamefont {A.~G.}\ \bibnamefont {Cs{\'{a}}sz{\'{a}}r}},\ }\bibfield  {title} {\bibinfo {title} {Toward black-box-type full- and reduced-dimensional variational (ro)vibrational computations},\ }\href {https://doi.org/10.1063/1.3076742} {\bibfield  {journal} {\bibinfo  {journal} {J. Chem. Phys.}\ }\textbf {\bibinfo {volume} {130}},\ \bibinfo {pages} {134112} (\bibinfo {year} {2009})}\BibitemShut {NoStop}%
\bibitem [{\citenamefont {Meyer}\ \emph {et~al.}(2009)\citenamefont {Meyer}, \citenamefont {Gatti},\ and\ \citenamefont {Worth}}]{Meyer:MCTDH:2009}%
  \BibitemOpen
  \bibinfo {editor} {\bibfnamefont {H.-D.}\ \bibnamefont {Meyer}}, \bibinfo {editor} {\bibfnamefont {F.}~\bibnamefont {Gatti}},\ and\ \bibinfo {editor} {\bibfnamefont {G.~A.}\ \bibnamefont {Worth}},\ eds.,\ \href {https://doi.org/10.1002/9783527627400} {\emph {\bibinfo {title} {Multidimensional Quantum Dynamics: {MCTDH} Theory and Applications}}}\ (\bibinfo  {publisher} {Wiley},\ \bibinfo {year} {2009})\BibitemShut {NoStop}%
\bibitem [{\citenamefont {Wang}(2015)}]{Wang_JPCA119_2015}%
  \BibitemOpen
  \bibfield  {author} {\bibinfo {author} {\bibfnamefont {H.}~\bibnamefont {Wang}},\ }\bibfield  {title} {\bibinfo {title} {Multilayer multiconfiguration time-dependent {H}artree theory},\ }\href {https://doi.org/10.1021/acs.jpca.5b03256} {\bibfield  {journal} {\bibinfo  {journal} {J. Phys. Chem. A}\ }\textbf {\bibinfo {volume} {119}},\ \bibinfo {pages} {7951} (\bibinfo {year} {2015})}\BibitemShut {NoStop}%
\bibitem [{\citenamefont {Bowman}\ \emph {et~al.}(2003)\citenamefont {Bowman}, \citenamefont {Carter},\ and\ \citenamefont {Huang}}]{Bowman:IRPC22:533}%
  \BibitemOpen
  \bibfield  {author} {\bibinfo {author} {\bibfnamefont {J.~M.}\ \bibnamefont {Bowman}}, \bibinfo {author} {\bibfnamefont {S.}~\bibnamefont {Carter}},\ and\ \bibinfo {author} {\bibfnamefont {X.}~\bibnamefont {Huang}},\ }\bibfield  {title} {\bibinfo {title} {{MULTIMODE}: A code to calculate rovibrational energies of polyatomic molecules},\ }\href {https://doi.org/10.1080/0144235031000124163} {\bibfield  {journal} {\bibinfo  {journal} {Int. Rev. Phys. Chem.}\ }\textbf {\bibinfo {volume} {22}},\ \bibinfo {pages} {533} (\bibinfo {year} {2003})}\BibitemShut {NoStop}%
\bibitem [{\citenamefont {Christiansen}(2004{\natexlab{a}})}]{Christiansen:JCP120:2140}%
  \BibitemOpen
  \bibfield  {author} {\bibinfo {author} {\bibfnamefont {O.}~\bibnamefont {Christiansen}},\ }\bibfield  {title} {\bibinfo {title} {A second quantization formulation of multimode dynamics},\ }\href {https://doi.org/10.1063/1.1637578} {\bibfield  {journal} {\bibinfo  {journal} {J. Chem. Phys.}\ }\textbf {\bibinfo {volume} {120}},\ \bibinfo {pages} {2140–2148} (\bibinfo {year} {2004}{\natexlab{a}})}\BibitemShut {NoStop}%
\bibitem [{\citenamefont {Hansen}\ \emph {et~al.}(2009)\citenamefont {Hansen}, \citenamefont {Sparta}, \citenamefont {Seidler}, \citenamefont {Toffoli},\ and\ \citenamefont {Christiansen}}]{Hansen:JCTC6:235}%
  \BibitemOpen
  \bibfield  {author} {\bibinfo {author} {\bibfnamefont {M.~B.}\ \bibnamefont {Hansen}}, \bibinfo {author} {\bibfnamefont {M.}~\bibnamefont {Sparta}}, \bibinfo {author} {\bibfnamefont {P.}~\bibnamefont {Seidler}}, \bibinfo {author} {\bibfnamefont {D.}~\bibnamefont {Toffoli}},\ and\ \bibinfo {author} {\bibfnamefont {O.}~\bibnamefont {Christiansen}},\ }\bibfield  {title} {\bibinfo {title} {New formulation and implementation of vibrational self-consistent field theory},\ }\href {https://doi.org/10.1021/ct9004454} {\bibfield  {journal} {\bibinfo  {journal} {J. Chem. Theory\ Comput.}\ }\textbf {\bibinfo {volume} {6}},\ \bibinfo {pages} {235–248} (\bibinfo {year} {2009})}\BibitemShut {NoStop}%
\bibitem [{\citenamefont {Christiansen}(2004{\natexlab{b}})}]{Christiansen:JCP120:2149}%
  \BibitemOpen
  \bibfield  {author} {\bibinfo {author} {\bibfnamefont {O.}~\bibnamefont {Christiansen}},\ }\bibfield  {title} {\bibinfo {title} {Vibrational coupled cluster theory},\ }\href {https://doi.org/10.1063/1.1637579} {\bibfield  {journal} {\bibinfo  {journal} {J. Chem. Phys.}\ }\textbf {\bibinfo {volume} {120}},\ \bibinfo {pages} {2149–2159} (\bibinfo {year} {2004}{\natexlab{b}})}\BibitemShut {NoStop}%
\bibitem [{\citenamefont {Saleh}\ and\ \citenamefont {Iske}(2025)}]{Saleh:CAOT20:21}%
  \BibitemOpen
  \bibfield  {author} {\bibinfo {author} {\bibfnamefont {Y.}~\bibnamefont {Saleh}}\ and\ \bibinfo {author} {\bibfnamefont {A.}~\bibnamefont {Iske}},\ }\bibfield  {title} {\bibinfo {title} {Inducing {R}iesz bases in {$L^{2}$} via composition operators},\ }\href {https://doi.org/10.1007/s11785-025-01874-5} {\bibfield  {journal} {\bibinfo  {journal} {Complex Anal. Oper. Theory}\ }\textbf {\bibinfo {volume} {20}},\ \bibinfo {pages} {21} (\bibinfo {year} {2025})}\BibitemShut {NoStop}%
\bibitem [{\citenamefont {Saleh}(2026)}]{Saleh:arXiv2604:16975}%
  \BibitemOpen
  \bibfield  {author} {\bibinfo {author} {\bibfnamefont {Y.}~\bibnamefont {Saleh}},\ }\href {https://doi.org/https://doi.org/10.48550/arXiv.2604.16975} {\bibinfo {title} {Convergence theory for hermite approximations under adaptive coordinate transformations}} (\bibinfo {year} {2026})\BibitemShut {NoStop}%
\bibitem [{\citenamefont {Schneider}\ and\ \citenamefont {Rauhut}(2024)}]{Schneider_JCP161_2024}%
  \BibitemOpen
  \bibfield  {author} {\bibinfo {author} {\bibfnamefont {M.}~\bibnamefont {Schneider}}\ and\ \bibinfo {author} {\bibfnamefont {G.}~\bibnamefont {Rauhut}},\ }\bibfield  {title} {\bibinfo {title} {Comparison of curvilinear coordinates within vibrational structure calculations based on automatically generated potential energy surfaces},\ }\href {https://doi.org/10.1063/5.0225991} {\bibfield  {journal} {\bibinfo  {journal} {J. Chem. Phys.}\ }\textbf {\bibinfo {volume} {161}},\ \bibinfo {pages} {094102} (\bibinfo {year} {2024})}\BibitemShut {NoStop}%
\bibitem [{\citenamefont {Mitra}\ \emph {et~al.}(2024)\citenamefont {Mitra}, \citenamefont {Sharma},\ and\ \citenamefont {Roy}}]{Mitra_PCCP26_2024}%
  \BibitemOpen
  \bibfield  {author} {\bibinfo {author} {\bibfnamefont {H.}~\bibnamefont {Mitra}}, \bibinfo {author} {\bibfnamefont {D.}~\bibnamefont {Sharma}},\ and\ \bibinfo {author} {\bibfnamefont {T.~K.}\ \bibnamefont {Roy}},\ }\bibfield  {title} {\bibinfo {title} {Vibrational mode tailoring approach: an efficient route to compute anharmonic molecular vibrations of large molecules},\ }\href {https://doi.org/10.1039/d4cp02812k} {\bibfield  {journal} {\bibinfo  {journal} {Phys. Chem. Chem. Phys.}\ }\textbf {\bibinfo {volume} {26}},\ \bibinfo {pages} {29432} (\bibinfo {year} {2024})}\BibitemShut {NoStop}%
\bibitem [{\citenamefont {Hellmers}\ \emph {et~al.}(2024)\citenamefont {Hellmers}, \citenamefont {Czember},\ and\ \citenamefont {K\"{o}nig}}]{Hellmers_PCCP26_2024}%
  \BibitemOpen
  \bibfield  {author} {\bibinfo {author} {\bibfnamefont {J.}~\bibnamefont {Hellmers}}, \bibinfo {author} {\bibfnamefont {P.}~\bibnamefont {Czember}},\ and\ \bibinfo {author} {\bibfnamefont {C.}~\bibnamefont {K\"{o}nig}},\ }\bibfield  {title} {\bibinfo {title} {Tailored anharmonic potential energy surfaces for infrared signatures},\ }\href {https://doi.org/10.1039/d4cp02916j} {\bibfield  {journal} {\bibinfo  {journal} {Phys. Chem. Chem. Phys.}\ }\textbf {\bibinfo {volume} {26}},\ \bibinfo {pages} {29732} (\bibinfo {year} {2024})}\BibitemShut {NoStop}%
\bibitem [{\citenamefont {Oenen}\ \emph {et~al.}(2024)\citenamefont {Oenen}, \citenamefont {Dinu},\ and\ \citenamefont {Liedl}}]{Oenen_JCP160_2024}%
  \BibitemOpen
  \bibfield  {author} {\bibinfo {author} {\bibfnamefont {K.}~\bibnamefont {Oenen}}, \bibinfo {author} {\bibfnamefont {D.~F.}\ \bibnamefont {Dinu}},\ and\ \bibinfo {author} {\bibfnamefont {K.~R.}\ \bibnamefont {Liedl}},\ }\bibfield  {title} {\bibinfo {title} {Determining internal coordinate sets for optimal representation of molecular vibration},\ }\href {https://doi.org/10.1063/5.0180657} {\bibfield  {journal} {\bibinfo  {journal} {J. Chem. Phys.}\ }\textbf {\bibinfo {volume} {160}},\ \bibinfo {pages} {014104} (\bibinfo {year} {2024})}\BibitemShut {NoStop}%
\bibitem [{\citenamefont {Zhanserkeev}\ \emph {et~al.}(2023)\citenamefont {Zhanserkeev}, \citenamefont {Yang},\ and\ \citenamefont {Steele}}]{Zhanserkeev_JCTC19_2023}%
  \BibitemOpen
  \bibfield  {author} {\bibinfo {author} {\bibfnamefont {A.~A.}\ \bibnamefont {Zhanserkeev}}, \bibinfo {author} {\bibfnamefont {E.~L.}\ \bibnamefont {Yang}},\ and\ \bibinfo {author} {\bibfnamefont {R.~P.}\ \bibnamefont {Steele}},\ }\bibfield  {title} {\bibinfo {title} {Accelerating anharmonic spectroscopy simulations via local-mode, multilevel methods},\ }\href {https://doi.org/10.1021/acs.jctc.3c00589} {\bibfield  {journal} {\bibinfo  {journal} {J. Chem. Theory Comput.}\ }\textbf {\bibinfo {volume} {19}},\ \bibinfo {pages} {5572} (\bibinfo {year} {2023})}\BibitemShut {NoStop}%
\bibitem [{\citenamefont {Panek}\ \emph {et~al.}(2019)\citenamefont {Panek}, \citenamefont {Hoeske},\ and\ \citenamefont {Jacob}}]{Panek_JCP15_2019}%
  \BibitemOpen
  \bibfield  {author} {\bibinfo {author} {\bibfnamefont {P.~T.}\ \bibnamefont {Panek}}, \bibinfo {author} {\bibfnamefont {A.~A.}\ \bibnamefont {Hoeske}},\ and\ \bibinfo {author} {\bibfnamefont {C.~R.}\ \bibnamefont {Jacob}},\ }\bibfield  {title} {\bibinfo {title} {On the choice of coordinates in anharmonic theoretical vibrational spectroscopy: Harmonic vs. anharmonic coupling in vibrational configuration interaction},\ }\href {https://doi.org/10.1063/1.5083186} {\bibfield  {journal} {\bibinfo  {journal} {J. Chem. Phys.}\ }\textbf {\bibinfo {volume} {150}},\ \bibinfo {pages} {054107} (\bibinfo {year} {2019})}\BibitemShut {NoStop}%
\bibitem [{\citenamefont {Ziegler}\ and\ \citenamefont {Rauhut}(2019)}]{Ziegler_JCTC15_2019}%
  \BibitemOpen
  \bibfield  {author} {\bibinfo {author} {\bibfnamefont {B.}~\bibnamefont {Ziegler}}\ and\ \bibinfo {author} {\bibfnamefont {G.}~\bibnamefont {Rauhut}},\ }\bibfield  {title} {\bibinfo {title} {Localized normal coordinates in accurate vibrational structure calculations: {B}enchmarks for small molecules},\ }\href {https://doi.org/10.1021/acs.jctc.9b00381} {\bibfield  {journal} {\bibinfo  {journal} {J. Chem. Theory Comput.}\ }\textbf {\bibinfo {volume} {15}},\ \bibinfo {pages} {4187} (\bibinfo {year} {2019})}\BibitemShut {NoStop}%
\bibitem [{\citenamefont {K\"{o}nig}\ and\ \citenamefont {Christiansen}(2016)}]{Koenig_JCP145_2016}%
  \BibitemOpen
  \bibfield  {author} {\bibinfo {author} {\bibfnamefont {C.}~\bibnamefont {K\"{o}nig}}\ and\ \bibinfo {author} {\bibfnamefont {O.}~\bibnamefont {Christiansen}},\ }\bibfield  {title} {\bibinfo {title} {Linear-scaling generation of potential energy surfaces using a double incremental expansion},\ }\href {https://doi.org/10.1063/1.4960189} {\bibfield  {journal} {\bibinfo  {journal} {J. Chem. Phys.}\ }\textbf {\bibinfo {volume} {145}},\ \bibinfo {pages} {064105} (\bibinfo {year} {2016})}\BibitemShut {NoStop}%
\bibitem [{\citenamefont {Zimmerman}\ and\ \citenamefont {Smereka}(2016)}]{Zimmerman_JCTC12_2016}%
  \BibitemOpen
  \bibfield  {author} {\bibinfo {author} {\bibfnamefont {P.~M.}\ \bibnamefont {Zimmerman}}\ and\ \bibinfo {author} {\bibfnamefont {P.}~\bibnamefont {Smereka}},\ }\bibfield  {title} {\bibinfo {title} {Optimizing vibrational coordinates to modulate intermode coupling},\ }\href {https://doi.org/10.1021/acs.jctc.5b01168} {\bibfield  {journal} {\bibinfo  {journal} {J. Chem. Theory Comput.}\ }\textbf {\bibinfo {volume} {12}},\ \bibinfo {pages} {1883} (\bibinfo {year} {2016})}\BibitemShut {NoStop}%
\bibitem [{\citenamefont {Panek}\ and\ \citenamefont {Jacob}(2014)}]{Panek_CPC15_2014}%
  \BibitemOpen
  \bibfield  {author} {\bibinfo {author} {\bibfnamefont {P.~T.}\ \bibnamefont {Panek}}\ and\ \bibinfo {author} {\bibfnamefont {C.~R.}\ \bibnamefont {Jacob}},\ }\bibfield  {title} {\bibinfo {title} {Efficient calculation of anharmonic vibrational spectra of large molecules with localized modes},\ }\href {https://doi.org/10.1002/cphc.201402251} {\bibfield  {journal} {\bibinfo  {journal} {ChemPhysChem}\ }\textbf {\bibinfo {volume} {15}},\ \bibinfo {pages} {3365} (\bibinfo {year} {2014})}\BibitemShut {NoStop}%
\bibitem [{\citenamefont {Cheng}\ and\ \citenamefont {Steele}(2014)}]{Cheng_JCP141_2014}%
  \BibitemOpen
  \bibfield  {author} {\bibinfo {author} {\bibfnamefont {X.}~\bibnamefont {Cheng}}\ and\ \bibinfo {author} {\bibfnamefont {R.~P.}\ \bibnamefont {Steele}},\ }\bibfield  {title} {\bibinfo {title} {Efficient anharmonic vibrational spectroscopy for large molecules using local-mode coordinates},\ }\href {https://doi.org/10.1063/1.4894507} {\bibfield  {journal} {\bibinfo  {journal} {J. Chem. Phys.}\ }\textbf {\bibinfo {volume} {141}},\ \bibinfo {pages} {104105} (\bibinfo {year} {2014})}\BibitemShut {NoStop}%
\bibitem [{\citenamefont {Wang}\ and\ \citenamefont {Carrington}(2008)}]{Wang:JCP129:234102}%
  \BibitemOpen
  \bibfield  {author} {\bibinfo {author} {\bibfnamefont {X.-G.}\ \bibnamefont {Wang}}\ and\ \bibinfo {author} {\bibfnamefont {T.}~\bibnamefont {Carrington}},\ }\bibfield  {title} {\bibinfo {title} {Vibrational energy levels of {CH}$_5^+$},\ }\href {https://doi.org/10.1063/1.3027825} {\bibfield  {journal} {\bibinfo  {journal} {J. Chem. Phys.}\ }\textbf {\bibinfo {volume} {129}},\ \bibinfo {pages} {234102} (\bibinfo {year} {2008})}\BibitemShut {NoStop}%
\bibitem [{\citenamefont {Gatti}\ \emph {et~al.}(1998)\citenamefont {Gatti}, \citenamefont {Iung}, \citenamefont {Menou}, \citenamefont {Justum}, \citenamefont {Nauts},\ and\ \citenamefont {Chapuisat}}]{Gatti:JCP108:8804}%
  \BibitemOpen
  \bibfield  {author} {\bibinfo {author} {\bibfnamefont {F.}~\bibnamefont {Gatti}}, \bibinfo {author} {\bibfnamefont {C.}~\bibnamefont {Iung}}, \bibinfo {author} {\bibfnamefont {M.}~\bibnamefont {Menou}}, \bibinfo {author} {\bibfnamefont {Y.}~\bibnamefont {Justum}}, \bibinfo {author} {\bibfnamefont {A.}~\bibnamefont {Nauts}},\ and\ \bibinfo {author} {\bibfnamefont {X.}~\bibnamefont {Chapuisat}},\ }\bibfield  {title} {\bibinfo {title} {Vector parametrization of the {N}-atom problem in quantum mechanics. {I}. {J}acobi vectors},\ }\href {https://doi.org/10.1063/1.476327} {\bibfield  {journal} {\bibinfo  {journal} {J. Chem. Phys.}\ }\textbf {\bibinfo {volume} {108}},\ \bibinfo {pages} {8804–8820} (\bibinfo {year} {1998})}\BibitemShut {NoStop}%
\bibitem [{\citenamefont {Leforestier}\ \emph {et~al.}(2001)\citenamefont {Leforestier}, \citenamefont {Viel}, \citenamefont {Gatti}, \citenamefont {Muñoz},\ and\ \citenamefont {Iung}}]{Leforestier:JCP114:2099}%
  \BibitemOpen
  \bibfield  {author} {\bibinfo {author} {\bibfnamefont {C.}~\bibnamefont {Leforestier}}, \bibinfo {author} {\bibfnamefont {A.}~\bibnamefont {Viel}}, \bibinfo {author} {\bibfnamefont {F.}~\bibnamefont {Gatti}}, \bibinfo {author} {\bibfnamefont {C.}~\bibnamefont {Muñoz}},\ and\ \bibinfo {author} {\bibfnamefont {C.}~\bibnamefont {Iung}},\ }\bibfield  {title} {\bibinfo {title} {The {J}acobi–{W}ilson method: {A} new approach to the description of polyatomic molecules},\ }\href {https://doi.org/10.1063/1.1337048} {\bibfield  {journal} {\bibinfo  {journal} {J. Chem. Phys.}\ }\textbf {\bibinfo {volume} {114}},\ \bibinfo {pages} {2099–2105} (\bibinfo {year} {2001})}\BibitemShut {NoStop}%
\bibitem [{\citenamefont {Bramley}\ and\ \citenamefont {Handy}(1993)}]{Bramley:JCP98:1378}%
  \BibitemOpen
  \bibfield  {author} {\bibinfo {author} {\bibfnamefont {M.~J.}\ \bibnamefont {Bramley}}\ and\ \bibinfo {author} {\bibfnamefont {N.~C.}\ \bibnamefont {Handy}},\ }\bibfield  {title} {\bibinfo {title} {Efficient calculation of rovibrational eigenstates of sequentially bonded four-atom molecules},\ }\href {https://doi.org/10.1063/1.464305} {\bibfield  {journal} {\bibinfo  {journal} {J. Chem. Phys.}\ }\textbf {\bibinfo {volume} {98}},\ \bibinfo {pages} {1378–1397} (\bibinfo {year} {1993})}\BibitemShut {NoStop}%
\bibitem [{\citenamefont {Iung}\ and\ \citenamefont {Gatti}(2005)}]{Iung:IJQC106:130}%
  \BibitemOpen
  \bibfield  {author} {\bibinfo {author} {\bibfnamefont {C.}~\bibnamefont {Iung}}\ and\ \bibinfo {author} {\bibfnamefont {F.}~\bibnamefont {Gatti}},\ }\bibfield  {title} {\bibinfo {title} {Polyspherical parametrization of an {N}‐atom system: Principles and applications},\ }\href {https://doi.org/10.1002/qua.20728} {\bibfield  {journal} {\bibinfo  {journal} {Int. J. Quantum Chem.}\ }\textbf {\bibinfo {volume} {106}},\ \bibinfo {pages} {130–151} (\bibinfo {year} {2005})}\BibitemShut {NoStop}%
\bibitem [{\citenamefont {Gatti}\ and\ \citenamefont {Iung}(2009)}]{Gatti:PhysRep484:1}%
  \BibitemOpen
  \bibfield  {author} {\bibinfo {author} {\bibfnamefont {F.}~\bibnamefont {Gatti}}\ and\ \bibinfo {author} {\bibfnamefont {C.}~\bibnamefont {Iung}},\ }\bibfield  {title} {\bibinfo {title} {Exact and constrained kinetic energy operators for polyatomic molecules: The polyspherical approach},\ }\href {https://doi.org/10.1016/j.physrep.2009.05.003} {\bibfield  {journal} {\bibinfo  {journal} {Phys. Rep.}\ }\textbf {\bibinfo {volume} {484}},\ \bibinfo {pages} {1–69} (\bibinfo {year} {2009})}\BibitemShut {NoStop}%
\bibitem [{\citenamefont {Klinting}\ \emph {et~al.}(2020)\citenamefont {Klinting}, \citenamefont {Lauvergnat},\ and\ \citenamefont {Christiansen}}]{Klinting:JCTC16:4505}%
  \BibitemOpen
  \bibfield  {author} {\bibinfo {author} {\bibfnamefont {E.~L.}\ \bibnamefont {Klinting}}, \bibinfo {author} {\bibfnamefont {D.}~\bibnamefont {Lauvergnat}},\ and\ \bibinfo {author} {\bibfnamefont {O.}~\bibnamefont {Christiansen}},\ }\bibfield  {title} {\bibinfo {title} {Vibrational coupled cluster computations in polyspherical coordinates with the exact analytical kinetic energy operator},\ }\href {https://doi.org/10.1021/acs.jctc.0c00261} {\bibfield  {journal} {\bibinfo  {journal} {J. Chem. Theory\ Comput.}\ }\textbf {\bibinfo {volume} {16}},\ \bibinfo {pages} {4505–4520} (\bibinfo {year} {2020})}\BibitemShut {NoStop}%
\bibitem [{\citenamefont {Yachmenev}\ and\ \citenamefont {Yurchenko}(2015)}]{Yachmenev:JCP143:014105}%
  \BibitemOpen
  \bibfield  {author} {\bibinfo {author} {\bibfnamefont {A.}~\bibnamefont {Yachmenev}}\ and\ \bibinfo {author} {\bibfnamefont {S.~N.}\ \bibnamefont {Yurchenko}},\ }\bibfield  {title} {\bibinfo {title} {Automatic differentiation method for numerical construction of the rotational-vibrational {H}amiltonian as a power series in the curvilinear internal coordinates using the {E}ckart frame},\ }\href {https://doi.org/10.1063/1.4923039} {\bibfield  {journal} {\bibinfo  {journal} {J. Chem. Phys.}\ }\textbf {\bibinfo {volume} {143}},\ \bibinfo {pages} {014105} (\bibinfo {year} {2015})}\BibitemShut {NoStop}%
\bibitem [{\citenamefont {Bramley}\ \emph {et~al.}(1991)\citenamefont {Bramley}, \citenamefont {Green},\ and\ \citenamefont {Handy}}]{Bramley_MolPhys73_1991}%
  \BibitemOpen
  \bibfield  {author} {\bibinfo {author} {\bibfnamefont {M.~J.}\ \bibnamefont {Bramley}}, \bibinfo {author} {\bibfnamefont {W.~H.}\ \bibnamefont {Green}},\ and\ \bibinfo {author} {\bibfnamefont {N.~C.}\ \bibnamefont {Handy}},\ }\bibfield  {title} {\bibinfo {title} {Vibration-rotation coordinates and kinetic energy operators for polyatomic molecules},\ }\href {https://doi.org/10.1080/00268979100101871} {\bibfield  {journal} {\bibinfo  {journal} {Mol. Phys.}\ }\textbf {\bibinfo {volume} {73}},\ \bibinfo {pages} {1183} (\bibinfo {year} {1991})}\BibitemShut {NoStop}%
\bibitem [{\citenamefont {Saleh}\ \emph {et~al.}(2025)\citenamefont {Saleh}, \citenamefont {Fern{\'a}ndez~Corral}, \citenamefont {Vogt}, \citenamefont {Iske}, \citenamefont {K{\"u}pper},\ and\ \citenamefont {Yachmenev}}]{Saleh:JCTC21:5221}%
  \BibitemOpen
  \bibfield  {author} {\bibinfo {author} {\bibfnamefont {Y.}~\bibnamefont {Saleh}}, \bibinfo {author} {\bibfnamefont {{\'A}.}~\bibnamefont {Fern{\'a}ndez~Corral}}, \bibinfo {author} {\bibfnamefont {E.}~\bibnamefont {Vogt}}, \bibinfo {author} {\bibfnamefont {A.}~\bibnamefont {Iske}}, \bibinfo {author} {\bibfnamefont {J.}~\bibnamefont {K{\"u}pper}},\ and\ \bibinfo {author} {\bibfnamefont {A.}~\bibnamefont {Yachmenev}},\ }\bibfield  {title} {\bibinfo {title} {Computing excited states of molecules using normalizing flows},\ }\href {https://doi.org/10.1021/acs.jctc.5c00590} {\bibfield  {journal} {\bibinfo  {journal} {J. Chem. Theory\ Comput.}\ }\textbf {\bibinfo {volume} {21}},\ \bibinfo {pages} {5221} (\bibinfo {year} {2025})}\BibitemShut {NoStop}%
\bibitem [{\citenamefont {Vogt}\ \emph {et~al.}(2025)\citenamefont {Vogt}, \citenamefont {Fern{\'a}ndez~Corral}, \citenamefont {Saleh},\ and\ \citenamefont {Yachmenev}}]{Vogt:JCP163:15}%
  \BibitemOpen
  \bibfield  {author} {\bibinfo {author} {\bibfnamefont {E.}~\bibnamefont {Vogt}}, \bibinfo {author} {\bibfnamefont {{\'A}.}~\bibnamefont {Fern{\'a}ndez~Corral}}, \bibinfo {author} {\bibfnamefont {Y.}~\bibnamefont {Saleh}},\ and\ \bibinfo {author} {\bibfnamefont {A.}~\bibnamefont {Yachmenev}},\ }\bibfield  {title} {\bibinfo {title} {Transferability and interpretability of vibrational normalizing-flow coordinates},\ }\href {https://doi.org/10.1063/5.0285954} {\bibfield  {journal} {\bibinfo  {journal} {J. Chem. Phys.}\ }\textbf {\bibinfo {volume} {163}},\ \bibinfo {pages} {154106} (\bibinfo {year} {2025})}\BibitemShut {NoStop}%
\bibitem [{\citenamefont {Vogt}\ \emph {et~al.}(2026{\natexlab{a}})\citenamefont {Vogt}, \citenamefont {Fern{\'a}ndez~Corral},\ and\ \citenamefont {Saleh}}]{Vogt:JCTC2212:6137}%
  \BibitemOpen
  \bibfield  {author} {\bibinfo {author} {\bibfnamefont {E.}~\bibnamefont {Vogt}}, \bibinfo {author} {\bibfnamefont {{\'A}.}~\bibnamefont {Fern{\'a}ndez~Corral}},\ and\ \bibinfo {author} {\bibfnamefont {Y.}~\bibnamefont {Saleh}},\ }\bibfield  {title} {\bibinfo {title} {Adaptive vibrational coordinates via symmetry-aware normalizing flows},\ }\href {https://doi.org/10.1021/acs.jctc.6c00224} {\bibfield  {journal} {\bibinfo  {journal} {J. Chem. Theory\ Comput.}\ }\textbf {\bibinfo {volume} {22}},\ \bibinfo {pages} {61376149} (\bibinfo {year} {2026}{\natexlab{a}})}\BibitemShut {NoStop}%
\bibitem [{\citenamefont {Thompson}\ and\ \citenamefont {Truhlar}(1982)}]{Thompson:JCP77:3031}%
  \BibitemOpen
  \bibfield  {author} {\bibinfo {author} {\bibfnamefont {T.~C.}\ \bibnamefont {Thompson}}\ and\ \bibinfo {author} {\bibfnamefont {D.~G.}\ \bibnamefont {Truhlar}},\ }\bibfield  {title} {\bibinfo {title} {Optimization of vibrational coordinates, with an application to the water molecule},\ }\href {https://doi.org/10.1063/1.444226} {\bibfield  {journal} {\bibinfo  {journal} {J. Chem. Phys.}\ }\textbf {\bibinfo {volume} {77}},\ \bibinfo {pages} {3031} (\bibinfo {year} {1982})}\BibitemShut {NoStop}%
\bibitem [{\citenamefont {Mayrhofer}\ and\ \citenamefont {Sibert}(1995)}]{Mayrhofer:TCA92:107}%
  \BibitemOpen
  \bibfield  {author} {\bibinfo {author} {\bibfnamefont {R.~C.}\ \bibnamefont {Mayrhofer}}\ and\ \bibinfo {author} {\bibfnamefont {E.~L.}\ \bibnamefont {Sibert}},\ }\bibfield  {title} {\bibinfo {title} {Investigating optimal coordinates for describing vibrational motion},\ }\href {https://doi.org/10.1007/bf01134217} {\bibfield  {journal} {\bibinfo  {journal} {Theor. Chim. Acta}\ }\textbf {\bibinfo {volume} {92}},\ \bibinfo {pages} {107–122} (\bibinfo {year} {1995})}\BibitemShut {NoStop}%
\bibitem [{\citenamefont {Zúñiga}\ \emph {et~al.}(2005)\citenamefont {Zúñiga}, \citenamefont {Picón}, \citenamefont {Bastida},\ and\ \citenamefont {Requena}}]{Zuniga:JCP122:224319}%
  \BibitemOpen
  \bibfield  {author} {\bibinfo {author} {\bibfnamefont {J.}~\bibnamefont {Zúñiga}}, \bibinfo {author} {\bibfnamefont {J.~A.~G.}\ \bibnamefont {Picón}}, \bibinfo {author} {\bibfnamefont {A.}~\bibnamefont {Bastida}},\ and\ \bibinfo {author} {\bibfnamefont {A.}~\bibnamefont {Requena}},\ }\bibfield  {title} {\bibinfo {title} {On the use of optimal internal vibrational coordinates for symmetrical bent triatomic molecules},\ }\href {https://doi.org/10.1063/1.1929738} {\bibfield  {journal} {\bibinfo  {journal} {J. Chem. Phys.}\ }\textbf {\bibinfo {volume} {122}},\ \bibinfo {pages} {224319} (\bibinfo {year} {2005})}\BibitemShut {NoStop}%
\bibitem [{\citenamefont {Zúñiga}\ \emph {et~al.}(2001)\citenamefont {Zúñiga}, \citenamefont {Bastida},\ and\ \citenamefont {Requena}}]{Zuniga:JCP115:139}%
  \BibitemOpen
  \bibfield  {author} {\bibinfo {author} {\bibfnamefont {J.}~\bibnamefont {Zúñiga}}, \bibinfo {author} {\bibfnamefont {A.}~\bibnamefont {Bastida}},\ and\ \bibinfo {author} {\bibfnamefont {A.}~\bibnamefont {Requena}},\ }\bibfield  {title} {\bibinfo {title} {Optimal generalized internal vibrational coordinates and potential energy surface for the ground electronic state of {SO}$_2$},\ }\href {https://doi.org/10.1063/1.1377893} {\bibfield  {journal} {\bibinfo  {journal} {J. Chem. Phys.}\ }\textbf {\bibinfo {volume} {115}},\ \bibinfo {pages} {139–148} (\bibinfo {year} {2001})}\BibitemShut {NoStop}%
\bibitem [{\citenamefont {Bulik}\ \emph {et~al.}(2017)\citenamefont {Bulik}, \citenamefont {Frisch},\ and\ \citenamefont {Vaccaro}}]{Bulik:JCP147:044110}%
  \BibitemOpen
  \bibfield  {author} {\bibinfo {author} {\bibfnamefont {I.~W.}\ \bibnamefont {Bulik}}, \bibinfo {author} {\bibfnamefont {M.~J.}\ \bibnamefont {Frisch}},\ and\ \bibinfo {author} {\bibfnamefont {P.~H.}\ \bibnamefont {Vaccaro}},\ }\bibfield  {title} {\bibinfo {title} {Vibrational self-consistent field theory using optimized curvilinear coordinates},\ }\href {https://doi.org/10.1063/1.4995440} {\bibfield  {journal} {\bibinfo  {journal} {J. Chem. Phys.}\ }\textbf {\bibinfo {volume} {147}},\ \bibinfo {pages} {044110} (\bibinfo {year} {2017})}\BibitemShut {NoStop}%
\bibitem [{\citenamefont {Bowman}\ \emph {et~al.}(1989)\citenamefont {Bowman}, \citenamefont {Zûñiga},\ and\ \citenamefont {Wierzbicki}}]{Bowman:JCP90:2708}%
  \BibitemOpen
  \bibfield  {author} {\bibinfo {author} {\bibfnamefont {J.~M.}\ \bibnamefont {Bowman}}, \bibinfo {author} {\bibfnamefont {J.}~\bibnamefont {Zûñiga}},\ and\ \bibinfo {author} {\bibfnamefont {A.}~\bibnamefont {Wierzbicki}},\ }\bibfield  {title} {\bibinfo {title} {Investigations of transformed mass-scaled {J}acobi coordinates for vibrations of polyatomic molecules with application to {H}$_2${O}},\ }\href {https://doi.org/10.1063/1.455918} {\bibfield  {journal} {\bibinfo  {journal} {J. Chem. Phys.}\ }\textbf {\bibinfo {volume} {90}},\ \bibinfo {pages} {2708–2713} (\bibinfo {year} {1989})}\BibitemShut {NoStop}%
\bibitem [{\citenamefont {Bačić}\ \emph {et~al.}(1986)\citenamefont {Bačić}, \citenamefont {Gerber},\ and\ \citenamefont {Ratner}}]{Bacic:JCP90:3606}%
  \BibitemOpen
  \bibfield  {author} {\bibinfo {author} {\bibfnamefont {Z.}~\bibnamefont {Bačić}}, \bibinfo {author} {\bibfnamefont {R.~B.}\ \bibnamefont {Gerber}},\ and\ \bibinfo {author} {\bibfnamefont {M.~A.}\ \bibnamefont {Ratner}},\ }\bibfield  {title} {\bibinfo {title} {Vibrational levels and tunneling dynamics by the optimal coordinates, self-consistent field method: A study of hydrocyanic acid. dblarw. hydroisocyanic acid},\ }\href@noop {} {\bibfield  {journal} {\bibinfo  {journal} {J. Chem. Phys.}\ }\textbf {\bibinfo {volume} {90}},\ \bibinfo {pages} {3606} (\bibinfo {year} {1986})}\BibitemShut {NoStop}%
\bibitem [{\citenamefont {Yagi}\ \emph {et~al.}(2012)\citenamefont {Yagi}, \citenamefont {Ke\c{c}eli},\ and\ \citenamefont {Hirata}}]{Yagi:JCP137:204118}%
  \BibitemOpen
  \bibfield  {author} {\bibinfo {author} {\bibfnamefont {K.}~\bibnamefont {Yagi}}, \bibinfo {author} {\bibfnamefont {M.}~\bibnamefont {Ke\c{c}eli}},\ and\ \bibinfo {author} {\bibfnamefont {S.}~\bibnamefont {Hirata}},\ }\bibfield  {title} {\bibinfo {title} {Optimized coordinates for anharmonic vibrational structure theories},\ }\href {https://doi.org/10.1063/1.4767776} {\bibfield  {journal} {\bibinfo  {journal} {J. Chem. Phys.}\ }\textbf {\bibinfo {volume} {137}},\ \bibinfo {pages} {204118} (\bibinfo {year} {2012})}\BibitemShut {NoStop}%
\bibitem [{\citenamefont {Thomsen}\ \emph {et~al.}(2014{\natexlab{a}})\citenamefont {Thomsen}, \citenamefont {Yagi},\ and\ \citenamefont {Christiansen}}]{Thomsen:JCP140:154102}%
  \BibitemOpen
  \bibfield  {author} {\bibinfo {author} {\bibfnamefont {B.}~\bibnamefont {Thomsen}}, \bibinfo {author} {\bibfnamefont {K.}~\bibnamefont {Yagi}},\ and\ \bibinfo {author} {\bibfnamefont {O.}~\bibnamefont {Christiansen}},\ }\bibfield  {title} {\bibinfo {title} {Optimized coordinates in vibrational coupled cluster calculations},\ }\href {https://doi.org/10.1063/1.4870775} {\bibfield  {journal} {\bibinfo  {journal} {J. Chem. Phys.}\ }\textbf {\bibinfo {volume} {140}},\ \bibinfo {pages} {154102} (\bibinfo {year} {2014}{\natexlab{a}})}\BibitemShut {NoStop}%
\bibitem [{\citenamefont {Chan}\ \emph {et~al.}(2012)\citenamefont {Chan}, \citenamefont {Manzhos}, \citenamefont {Carrington},\ and\ \citenamefont {Yamashita}}]{Chan:JCTC8:6}%
  \BibitemOpen
  \bibfield  {author} {\bibinfo {author} {\bibfnamefont {M.}~\bibnamefont {Chan}}, \bibinfo {author} {\bibfnamefont {S.}~\bibnamefont {Manzhos}}, \bibinfo {author} {\bibfnamefont {T.~J.}\ \bibnamefont {Carrington}},\ and\ \bibinfo {author} {\bibfnamefont {K.}~\bibnamefont {Yamashita}},\ }\bibfield  {title} {\bibinfo {title} {Parameterized bases for calculating vibrational spectra directly from \emph{ab initio} data using rectangular collocation},\ }\href {https://doi.org/10.1021/ct300248n} {\bibfield  {journal} {\bibinfo  {journal} {J. Chem. Theory\ Comput.}\ }\textbf {\bibinfo {volume} {8}},\ \bibinfo {pages} {2053} (\bibinfo {year} {2012})}\BibitemShut {NoStop}%
\bibitem [{\citenamefont {Yachmenev}\ and\ \citenamefont {Rauhut}(2026{\natexlab{a}})}]{Yachmenev_JCP165_2026}%
  \BibitemOpen
  \bibfield  {author} {\bibinfo {author} {\bibfnamefont {A.}~\bibnamefont {Yachmenev}}\ and\ \bibinfo {author} {\bibfnamefont {G.}~\bibnamefont {Rauhut}},\ }\bibfield  {title} {\bibinfo {title} {Optimized curvilinear coordinates in vibration correlation methods: Quasi-degenerate perturbation theory},\ }\href {https://doi.org/10.1063/5.0340086} {\bibfield  {journal} {\bibinfo  {journal} {J. Chem. Phys.}\ }\textbf {\bibinfo {volume} {165}},\ \bibinfo {pages} {024105} (\bibinfo {year} {2026}{\natexlab{a}})}\BibitemShut {NoStop}%
\bibitem [{\citenamefont {Yachmenev}\ and\ \citenamefont {Rauhut}(2026{\natexlab{b}})}]{Yachmenev_JCP165_2026_2}%
  \BibitemOpen
  \bibfield  {author} {\bibinfo {author} {\bibfnamefont {A.}~\bibnamefont {Yachmenev}}\ and\ \bibinfo {author} {\bibfnamefont {G.}~\bibnamefont {Rauhut}},\ }\bibfield  {title} {\bibinfo {title} {How much do vscf optimized curvilinear coordinates accelerate the convergence of state-specific vci calculations?},\ }\href {https://doi.org/10.1063/5.0359790} {\bibfield  {journal} {\bibinfo  {journal} {J. Chem. Phys.}\ }\textbf {\bibinfo {volume} {165}},\ \bibinfo {pages} {161102} (\bibinfo {year} {2026}{\natexlab{b}})}\BibitemShut {NoStop}%
\bibitem [{\citenamefont {Zhang}\ \emph {et~al.}(2024)\citenamefont {Zhang}, \citenamefont {Wang},\ and\ \citenamefont {Wang}}]{Zhang_JCP161_2024}%
  \BibitemOpen
  \bibfield  {author} {\bibinfo {author} {\bibfnamefont {Q.}~\bibnamefont {Zhang}}, \bibinfo {author} {\bibfnamefont {R.-S.}\ \bibnamefont {Wang}},\ and\ \bibinfo {author} {\bibfnamefont {L.}~\bibnamefont {Wang}},\ }\bibfield  {title} {\bibinfo {title} {Neural canonical transformations for vibrational spectra of molecules},\ }\href {https://doi.org/10.1063/5.0209255} {\bibfield  {journal} {\bibinfo  {journal} {J. Chem. Phys.}\ }\textbf {\bibinfo {volume} {161}},\ \bibinfo {pages} {024103} (\bibinfo {year} {2024})}\BibitemShut {NoStop}%
\bibitem [{\citenamefont {Carter}\ and\ \citenamefont {Bowman}(1998)}]{Carter:JCP108:11}%
  \BibitemOpen
  \bibfield  {author} {\bibinfo {author} {\bibfnamefont {S.}~\bibnamefont {Carter}}\ and\ \bibinfo {author} {\bibfnamefont {J.~M.}\ \bibnamefont {Bowman}},\ }\bibfield  {title} {\bibinfo {title} {The adiabatic rotation approximation for rovibrational energies of many-mode systems: Description and tests of the method},\ }\href {https://doi.org/https://doi.org/10.1063/1.475852} {\bibfield  {journal} {\bibinfo  {journal} {J. Chem. Phys.}\ }\textbf {\bibinfo {volume} {108}},\ \bibinfo {pages} {4397} (\bibinfo {year} {1998})}\BibitemShut {NoStop}%
\bibitem [{\citenamefont {Carter}\ \emph {et~al.}(1998)\citenamefont {Carter}, \citenamefont {Bowman},\ and\ \citenamefont {Handy}}]{Carter:TCA100:1}%
  \BibitemOpen
  \bibfield  {author} {\bibinfo {author} {\bibfnamefont {S.}~\bibnamefont {Carter}}, \bibinfo {author} {\bibfnamefont {J.~M.}\ \bibnamefont {Bowman}},\ and\ \bibinfo {author} {\bibfnamefont {N.~C.}\ \bibnamefont {Handy}},\ }\bibfield  {title} {\bibinfo {title} {Extensions and tests of “multimode”: a code to obtain accurate vibration/rotation energies of many-mode molecules},\ }\href {https://doi.org/https://doi.org/10.1007/s002140050379} {\bibfield  {journal} {\bibinfo  {journal} {Theor. Chem. Acc.}\ }\textbf {\bibinfo {volume} {100}},\ \bibinfo {pages} {191} (\bibinfo {year} {1998})}\BibitemShut {NoStop}%
\bibitem [{\citenamefont {Carter}\ \emph {et~al.}(2009)\citenamefont {Carter}, \citenamefont {Sharma}, \citenamefont {Bowman}, \citenamefont {Rosmus},\ and\ \citenamefont {Tarroni}}]{Carter:JCP131:22}%
  \BibitemOpen
  \bibfield  {author} {\bibinfo {author} {\bibfnamefont {S.}~\bibnamefont {Carter}}, \bibinfo {author} {\bibfnamefont {A.~R.}\ \bibnamefont {Sharma}}, \bibinfo {author} {\bibfnamefont {J.~M.}\ \bibnamefont {Bowman}}, \bibinfo {author} {\bibfnamefont {P.}~\bibnamefont {Rosmus}},\ and\ \bibinfo {author} {\bibfnamefont {R.}~\bibnamefont {Tarroni}},\ }\bibfield  {title} {\bibinfo {title} {Calculations of rovibrational energies and dipole transition intensities for polyatomic molecules using {MULTIMODE}},\ }\href {https://doi.org/https://doi.org/10.1063/1.3266577} {\bibfield  {journal} {\bibinfo  {journal} {J. Chem. Phys.}\ }\textbf {\bibinfo {volume} {131}},\ \bibinfo {pages} {224106} (\bibinfo {year} {2009})}\BibitemShut {NoStop}%
\bibitem [{\citenamefont {Thomsen}\ \emph {et~al.}(2014{\natexlab{b}})\citenamefont {Thomsen}, \citenamefont {Yagi},\ and\ \citenamefont {Christiansen}}]{Thomsen:CPL610:288}%
  \BibitemOpen
  \bibfield  {author} {\bibinfo {author} {\bibfnamefont {B.}~\bibnamefont {Thomsen}}, \bibinfo {author} {\bibfnamefont {K.}~\bibnamefont {Yagi}},\ and\ \bibinfo {author} {\bibfnamefont {O.}~\bibnamefont {Christiansen}},\ }\bibfield  {title} {\bibinfo {title} {A simple state-average procedure determining optimal coordinates for anharmonic vibrational calculations},\ }\href {https://doi.org/https://doi.org/10.1016/j.cplett.2014.07.043} {\bibfield  {journal} {\bibinfo  {journal} {Chem. Phys. Lett.}\ }\textbf {\bibinfo {volume} {610-611}},\ \bibinfo {pages} {288} (\bibinfo {year} {2014}{\natexlab{b}})}\BibitemShut {NoStop}%
\bibitem [{\citenamefont {Avila}\ and\ \citenamefont {M{\'{a}}tyus}(2019)}]{Avila:JCP150:174107}%
  \BibitemOpen
  \bibfield  {author} {\bibinfo {author} {\bibfnamefont {G.}~\bibnamefont {Avila}}\ and\ \bibinfo {author} {\bibfnamefont {E.}~\bibnamefont {M{\'{a}}tyus}},\ }\bibfield  {title} {\bibinfo {title} {Toward breaking the curse of dimensionality in (ro)vibrational computations of molecular systems with multiple large-amplitude motions},\ }\href {https://doi.org/10.1063/1.5090846} {\bibfield  {journal} {\bibinfo  {journal} {J. Chem. Phys.}\ }\textbf {\bibinfo {volume} {150}},\ \bibinfo {pages} {174107} (\bibinfo {year} {2019})}\BibitemShut {NoStop}%
\bibitem [{\citenamefont {Yachmenev}\ \emph {et~al.}(2025)\citenamefont {Yachmenev}, \citenamefont {Vogt}, \citenamefont {Corral},\ and\ \citenamefont {Saleh}}]{Yachmenev:JCP163:7}%
  \BibitemOpen
  \bibfield  {author} {\bibinfo {author} {\bibfnamefont {A.}~\bibnamefont {Yachmenev}}, \bibinfo {author} {\bibfnamefont {E.}~\bibnamefont {Vogt}}, \bibinfo {author} {\bibfnamefont {{\'A}.~F.}\ \bibnamefont {Corral}},\ and\ \bibinfo {author} {\bibfnamefont {Y.}~\bibnamefont {Saleh}},\ }\bibfield  {title} {\bibinfo {title} {Taylor-mode automatic differentiation for constructing molecular rovibrational hamiltonian operators},\ }\href {https://doi.org/https://doi.org/10.1063/5.0287347} {\bibfield  {journal} {\bibinfo  {journal} {J. Chem. Phys.}\ }\textbf {\bibinfo {volume} {163}},\ \bibinfo {pages} {072501} (\bibinfo {year} {2025})}\BibitemShut {NoStop}%
\bibitem [{\citenamefont {Bader}\ \emph {et~al.}(2023)\citenamefont {Bader}, \citenamefont {Lauvergnat},\ and\ \citenamefont {Christiansen}}]{Bader_JCP159_2023}%
  \BibitemOpen
  \bibfield  {author} {\bibinfo {author} {\bibfnamefont {F.}~\bibnamefont {Bader}}, \bibinfo {author} {\bibfnamefont {D.}~\bibnamefont {Lauvergnat}},\ and\ \bibinfo {author} {\bibfnamefont {O.}~\bibnamefont {Christiansen}},\ }\bibfield  {title} {\bibinfo {title} {Vibrationally correlated calculations in polyspherical coordinates: {T}aylor expansion-based kinetic energy operators},\ }\href {https://doi.org/10.1063/5.0171912} {\bibfield  {journal} {\bibinfo  {journal} {J. Chem. Phys.}\ }\textbf {\bibinfo {volume} {159}},\ \bibinfo {pages} {214107} (\bibinfo {year} {2023})}\BibitemShut {NoStop}%
\bibitem [{\citenamefont {Schr\"{o}der}(2020)}]{Schroeder_JCP152_2020}%
  \BibitemOpen
  \bibfield  {author} {\bibinfo {author} {\bibfnamefont {M.}~\bibnamefont {Schr\"{o}der}},\ }\bibfield  {title} {\bibinfo {title} {Transforming high-dimensional potential energy surfaces into a canonical polyadic decomposition using {M}onte {C}arlo methods},\ }\href {https://doi.org/10.1063/1.5140085} {\bibfield  {journal} {\bibinfo  {journal} {J. Chem. Phys.}\ }\textbf {\bibinfo {volume} {152}},\ \bibinfo {pages} {024108} (\bibinfo {year} {2020})}\BibitemShut {NoStop}%
\bibitem [{\citenamefont {Schr\"{o}der}\ and\ \citenamefont {Meyer}(2017)}]{Schroeder_JCP147_2017}%
  \BibitemOpen
  \bibfield  {author} {\bibinfo {author} {\bibfnamefont {M.}~\bibnamefont {Schr\"{o}der}}\ and\ \bibinfo {author} {\bibfnamefont {H.-D.}\ \bibnamefont {Meyer}},\ }\bibfield  {title} {\bibinfo {title} {Transforming high-dimensional potential energy surfaces into sum-of-products form using {M}onte {C}arlo methods},\ }\href {https://doi.org/10.1063/1.4991851} {\bibfield  {journal} {\bibinfo  {journal} {J. Chem. Phys.}\ }\textbf {\bibinfo {volume} {147}},\ \bibinfo {pages} {064105} (\bibinfo {year} {2017})}\BibitemShut {NoStop}%
\bibitem [{\citenamefont {Ziegler}\ and\ \citenamefont {Rauhut}(2016)}]{Ziegler_JCP144_2016}%
  \BibitemOpen
  \bibfield  {author} {\bibinfo {author} {\bibfnamefont {B.}~\bibnamefont {Ziegler}}\ and\ \bibinfo {author} {\bibfnamefont {G.}~\bibnamefont {Rauhut}},\ }\bibfield  {title} {\bibinfo {title} {Efficient generation of sum-of-products representations of high-dimensional potential energy surfaces based on multimode expansions},\ }\href {https://doi.org/10.1063/1.4943985} {\bibfield  {journal} {\bibinfo  {journal} {J. Chem. Phys.}\ }\textbf {\bibinfo {volume} {144}},\ \bibinfo {pages} {114114} (\bibinfo {year} {2016})}\BibitemShut {NoStop}%
\bibitem [{\citenamefont {Sadri}\ \emph {et~al.}(2014)\citenamefont {Sadri}, \citenamefont {Lauvergnat}, \citenamefont {Gatti},\ and\ \citenamefont {Meyer}}]{Sadri_JCP141_2014}%
  \BibitemOpen
  \bibfield  {author} {\bibinfo {author} {\bibfnamefont {K.}~\bibnamefont {Sadri}}, \bibinfo {author} {\bibfnamefont {D.}~\bibnamefont {Lauvergnat}}, \bibinfo {author} {\bibfnamefont {F.}~\bibnamefont {Gatti}},\ and\ \bibinfo {author} {\bibfnamefont {H.-D.}\ \bibnamefont {Meyer}},\ }\bibfield  {title} {\bibinfo {title} {Rovibrational spectroscopy using a kinetic energy operator in {E}ckart frame and the multi-configuration time-dependent {Hartree} {(MCTDH)} approach},\ }\href {https://doi.org/10.1063/1.4895557} {\bibfield  {journal} {\bibinfo  {journal} {J. Chem. Phys.}\ }\textbf {\bibinfo {volume} {141}},\ \bibinfo {pages} {114101} (\bibinfo {year} {2014})}\BibitemShut {NoStop}%
\bibitem [{\citenamefont {Yachmenev}\ and\ \citenamefont {Rauhut}(2026{\natexlab{c}})}]{Yachmenev:arXiv2612:28955}%
  \BibitemOpen
  \bibfield  {author} {\bibinfo {author} {\bibfnamefont {A.}~\bibnamefont {Yachmenev}}\ and\ \bibinfo {author} {\bibfnamefont {G.}~\bibnamefont {Rauhut}},\ }\href {https://doi.org/10.48550/arXiv.2612.28955} {\bibinfo {title} {Automated sum-of-products construction of rovibrational kinetic energy operators in curvilinear coordinates without {T}aylor expansion, multidimensional fitting, or symbolic algebra}} (\bibinfo {year} {2026}{\natexlab{c}}),\ \Eprint {https://arxiv.org/abs/2612.28955} {arXiv:2612.28955 [physics.atm-clus]} \BibitemShut {NoStop}%
\bibitem [{\citenamefont {Charpentier}\ and\ \citenamefont {Utke}(2009)}]{Charpentier_Rapsodia_2009}%
  \BibitemOpen
  \bibfield  {author} {\bibinfo {author} {\bibfnamefont {I.}~\bibnamefont {Charpentier}}\ and\ \bibinfo {author} {\bibfnamefont {J.}~\bibnamefont {Utke}},\ }\bibfield  {title} {\bibinfo {title} {Fast higher-order derivative tensors with {R}apsodia},\ }\href {https://doi.org/10.1080/10556780802413769} {\bibfield  {journal} {\bibinfo  {journal} {Optim. Methods Softw.}\ }\textbf {\bibinfo {volume} {24}},\ \bibinfo {pages} {1} (\bibinfo {year} {2009})}\BibitemShut {NoStop}%
\bibitem [{aut(2026)}]{autodiff_tools}%
  \BibitemOpen
  \href@noop {} {\bibinfo {title} {Autodiff: Tools}},\ \bibinfo {howpublished} {\url{https://autodiff.org/?module=Tools}} (\bibinfo {year} {2026})\BibitemShut {NoStop}%
\bibitem [{\citenamefont {Bradbury}\ \emph {et~al.}(2018)\citenamefont {Bradbury}, \citenamefont {Frostig}, \citenamefont {Hawkins}, \citenamefont {Johnson}, \citenamefont {Leary}, \citenamefont {Maclaurin}, \citenamefont {Necula}, \citenamefont {Paszke}, \citenamefont {Vander{P}las}, \citenamefont {Wanderman-{M}ilne},\ and\ \citenamefont {Zhang}}]{jax2018github}%
  \BibitemOpen
  \bibfield  {author} {\bibinfo {author} {\bibfnamefont {J.}~\bibnamefont {Bradbury}}, \bibinfo {author} {\bibfnamefont {R.}~\bibnamefont {Frostig}}, \bibinfo {author} {\bibfnamefont {P.}~\bibnamefont {Hawkins}}, \bibinfo {author} {\bibfnamefont {M.~J.}\ \bibnamefont {Johnson}}, \bibinfo {author} {\bibfnamefont {C.}~\bibnamefont {Leary}}, \bibinfo {author} {\bibfnamefont {D.}~\bibnamefont {Maclaurin}}, \bibinfo {author} {\bibfnamefont {G.}~\bibnamefont {Necula}}, \bibinfo {author} {\bibfnamefont {A.}~\bibnamefont {Paszke}}, \bibinfo {author} {\bibfnamefont {J.}~\bibnamefont {Vander{P}las}}, \bibinfo {author} {\bibfnamefont {S.}~\bibnamefont {Wanderman-{M}ilne}},\ and\ \bibinfo {author} {\bibfnamefont {Q.}~\bibnamefont {Zhang}},\ }\href {http://github.com/google/jax} {\bibinfo {title} {{JAX}: composable transformations of {P}ython+{N}um{P}y programs}} (\bibinfo {year} {2018})\BibitemShut {NoStop}%
\bibitem [{\citenamefont {Moses}\ and\ \citenamefont {Churavy}(2020)}]{Moses:Neurips2020:12472}%
  \BibitemOpen
  \bibfield  {author} {\bibinfo {author} {\bibfnamefont {W.}~\bibnamefont {Moses}}\ and\ \bibinfo {author} {\bibfnamefont {V.}~\bibnamefont {Churavy}},\ }\bibfield  {title} {\bibinfo {title} {Instead of rewriting foreign code for machine learning, automatically synthesize fast gradients},\ }in\ \href {https://proceedings.neurips.cc/paper/2020/file/9332c513ef44b682e9347822c2e457ac-Paper.pdf} {\emph {\bibinfo {booktitle} {Advances in Neural Information Processing Systems}}},\ Vol.~\bibinfo {volume} {33},\ \bibinfo {editor} {edited by\ \bibinfo {editor} {\bibfnamefont {H.}~\bibnamefont {Larochelle}}, \bibinfo {editor} {\bibfnamefont {M.}~\bibnamefont {Ranzato}}, \bibinfo {editor} {\bibfnamefont {R.}~\bibnamefont {Hadsell}}, \bibinfo {editor} {\bibfnamefont {M.~F.}\ \bibnamefont {Balcan}},\ and\ \bibinfo {editor} {\bibfnamefont {H.}~\bibnamefont {Lin}}}\ (\bibinfo  {publisher} {Curran Associates, Inc.},\ \bibinfo {year} {2020})\ pp.\ \bibinfo {pages} {12472--12485}\BibitemShut {NoStop}%
\bibitem [{\citenamefont {Moses}\ \emph {et~al.}(2021)\citenamefont {Moses}, \citenamefont {Churavy}, \citenamefont {Paehler}, \citenamefont {H\"{u}ckelheim}, \citenamefont {Narayanan}, \citenamefont {Schanen},\ and\ \citenamefont {Doerfert}}]{Moses:ICHPC2021:61}%
  \BibitemOpen
  \bibfield  {author} {\bibinfo {author} {\bibfnamefont {W.~S.}\ \bibnamefont {Moses}}, \bibinfo {author} {\bibfnamefont {V.}~\bibnamefont {Churavy}}, \bibinfo {author} {\bibfnamefont {L.}~\bibnamefont {Paehler}}, \bibinfo {author} {\bibfnamefont {J.}~\bibnamefont {H\"{u}ckelheim}}, \bibinfo {author} {\bibfnamefont {S.~H.~K.}\ \bibnamefont {Narayanan}}, \bibinfo {author} {\bibfnamefont {M.}~\bibnamefont {Schanen}},\ and\ \bibinfo {author} {\bibfnamefont {J.}~\bibnamefont {Doerfert}},\ }\bibfield  {title} {\bibinfo {title} {Reverse-mode automatic differentiation and optimization of {GPU} kernels via {Enzyme}},\ }in\ \href {https://doi.org/10.1145/3458817.3476165} {\emph {\bibinfo {booktitle} {Proceedings of the International Conference for High Performance Computing, Networking, Storage and Analysis}}},\ \bibinfo {series and number} {SC '21}\ (\bibinfo  {publisher} {Association for Computing Machinery},\ \bibinfo {address} {New York, NY, USA},\ \bibinfo {year} {2021})\BibitemShut {NoStop}%
\bibitem [{\citenamefont {Moses}\ \emph {et~al.}(2022)\citenamefont {Moses}, \citenamefont {Narayanan}, \citenamefont {Paehler}, \citenamefont {Churavy}, \citenamefont {Schanen}, \citenamefont {H\"{u}ckelheim}, \citenamefont {Doerfert},\ and\ \citenamefont {Hovland}}]{Moses:ICHPC2022:60}%
  \BibitemOpen
  \bibfield  {author} {\bibinfo {author} {\bibfnamefont {W.~S.}\ \bibnamefont {Moses}}, \bibinfo {author} {\bibfnamefont {S.~H.~K.}\ \bibnamefont {Narayanan}}, \bibinfo {author} {\bibfnamefont {L.}~\bibnamefont {Paehler}}, \bibinfo {author} {\bibfnamefont {V.}~\bibnamefont {Churavy}}, \bibinfo {author} {\bibfnamefont {M.}~\bibnamefont {Schanen}}, \bibinfo {author} {\bibfnamefont {J.}~\bibnamefont {H\"{u}ckelheim}}, \bibinfo {author} {\bibfnamefont {J.}~\bibnamefont {Doerfert}},\ and\ \bibinfo {author} {\bibfnamefont {P.}~\bibnamefont {Hovland}},\ }\bibfield  {title} {\bibinfo {title} {Scalable automatic differentiation of multiple parallel paradigms through compiler augmentation},\ }in\ \href@noop {} {\emph {\bibinfo {booktitle} {Proceedings of the International Conference on High Performance Computing, Networking, Storage and Analysis}}},\ \bibinfo {series and number} {SC '22}\ (\bibinfo  {publisher} {IEEE Press},\ \bibinfo {year} {2022})\BibitemShut {NoStop}%
\bibitem [{\citenamefont {S{\o}rensen}(1979)}]{Sorensen:LargeAmplitudes:1979}%
  \BibitemOpen
  \bibfield  {author} {\bibinfo {author} {\bibfnamefont {G.~O.}\ \bibnamefont {S{\o}rensen}},\ }\bibfield  {title} {\bibinfo {title} {A new approach to the hamiltonian of nonrigid molecules},\ }in\ \href {https://doi.org/10.1007/bfb0048009} {\emph {\bibinfo {booktitle} {Large Amplitude Motion in Molecules {II}}}}\ (\bibinfo  {publisher} {Springer Verlag},\ \bibinfo {year} {1979})\ pp.\ \bibinfo {pages} {97--175}\BibitemShut {NoStop}%
\bibitem [{\citenamefont {Krasnoshchekov}\ \emph {et~al.}(2014)\citenamefont {Krasnoshchekov}, \citenamefont {Isayeva},\ and\ \citenamefont {Stepanov}}]{Krasnoshchekov:JCP140:154104}%
  \BibitemOpen
  \bibfield  {author} {\bibinfo {author} {\bibfnamefont {S.~V.}\ \bibnamefont {Krasnoshchekov}}, \bibinfo {author} {\bibfnamefont {E.~V.}\ \bibnamefont {Isayeva}},\ and\ \bibinfo {author} {\bibfnamefont {N.~F.}\ \bibnamefont {Stepanov}},\ }\bibfield  {title} {\bibinfo {title} {Determination of the {E}ckart molecule-fixed frame by use of the apparatus of quaternion algebra},\ }\href {https://doi.org/10.1063/1.4870936} {\bibfield  {journal} {\bibinfo  {journal} {J. Chem. Phys.}\ }\textbf {\bibinfo {volume} {140}},\ \bibinfo {pages} {154104} (\bibinfo {year} {2014})}\BibitemShut {NoStop}%
\bibitem [{\citenamefont {Van~Mourik}\ \emph {et~al.}(2001)\citenamefont {Van~Mourik}, \citenamefont {Harris}, \citenamefont {Polyansky}, \citenamefont {Tennyson}, \citenamefont {Cs{\'a}sz{\'a}r},\ and\ \citenamefont {Knowles}}]{Mourik:JCP115:3706}%
  \BibitemOpen
  \bibfield  {author} {\bibinfo {author} {\bibfnamefont {T.}~\bibnamefont {Van~Mourik}}, \bibinfo {author} {\bibfnamefont {G.~J.}\ \bibnamefont {Harris}}, \bibinfo {author} {\bibfnamefont {O.~L.}\ \bibnamefont {Polyansky}}, \bibinfo {author} {\bibfnamefont {J.}~\bibnamefont {Tennyson}}, \bibinfo {author} {\bibfnamefont {A.~G.}\ \bibnamefont {Cs{\'a}sz{\'a}r}},\ and\ \bibinfo {author} {\bibfnamefont {P.~J.}\ \bibnamefont {Knowles}},\ }\bibfield  {title} {\bibinfo {title} {\emph{Ab initio} global potential, dipole, adiabatic, and relativistic correction surfaces for the {HCN}--{HNC} system},\ }\href {https://doi.org/10.1063/1.1383586} {\bibfield  {journal} {\bibinfo  {journal} {J. Chem. Phys.}\ }\textbf {\bibinfo {volume} {115}},\ \bibinfo {pages} {3706} (\bibinfo {year} {2001})}\BibitemShut {NoStop}%
\bibitem [{\citenamefont {Vogt}\ \emph {et~al.}(2026{\natexlab{b}})\citenamefont {Vogt}, \citenamefont {Fern\'andez~Corral},\ and\ \citenamefont {Saleh}}]{Vogt_JCTC22_2026}%
  \BibitemOpen
  \bibfield  {author} {\bibinfo {author} {\bibfnamefont {E.}~\bibnamefont {Vogt}}, \bibinfo {author} {\bibfnamefont {A.}~\bibnamefont {Fern\'andez~Corral}},\ and\ \bibinfo {author} {\bibfnamefont {Y.}~\bibnamefont {Saleh}},\ }\bibfield  {title} {\bibinfo {title} {Adaptive vibrational coordinates via symmetry-aware normalizing flows},\ }\href {https://doi.org/10.1021/acs.jctc.6c00224} {\bibfield  {journal} {\bibinfo  {journal} {J. Chem. Theory Comput.}\ }\textbf {\bibinfo {volume} {22}},\ \bibinfo {pages} {6137} (\bibinfo {year} {2026}{\natexlab{b}})}\BibitemShut {NoStop}%
\bibitem [{\citenamefont {DeepMind}\ \emph {et~al.}(2020)\citenamefont {DeepMind}, \citenamefont {Babuschkin}, \citenamefont {Baumli}, \citenamefont {Bell}, \citenamefont {Bhupatiraju}, \citenamefont {Bruce}, \citenamefont {Buchlovsky}, \citenamefont {Budden}, \citenamefont {Cai}, \citenamefont {Clark}, \citenamefont {Danihelka}, \citenamefont {Dedieu}, \citenamefont {Fantacci}, \citenamefont {Godwin}, \citenamefont {Jones}, \citenamefont {Hemsley}, \citenamefont {Hennigan}, \citenamefont {Hessel}, \citenamefont {Hou}, \citenamefont {Kapturowski}, \citenamefont {Keck}, \citenamefont {Kemaev}, \citenamefont {King}, \citenamefont {Kunesch}, \citenamefont {Martens}, \citenamefont {Merzic}, \citenamefont {Mikulik}, \citenamefont {Norman}, \citenamefont {Papamakarios}, \citenamefont {Quan}, \citenamefont {Ring}, \citenamefont {Ruiz}, \citenamefont {Sanchez}, \citenamefont {Sartran}, \citenamefont {Schneider}, \citenamefont {Sezener}, \citenamefont {Spencer}, \citenamefont {Srinivasan}, \citenamefont {Stanojevi\'{c}}, \citenamefont {Stokowiec}, \citenamefont {Wang}, \citenamefont {Zhou},\ and\ \citenamefont {Viola}}]{deepmind2020jax}%
  \BibitemOpen
  \bibfield  {author} {\bibinfo {author} {\bibnamefont {DeepMind}}, \bibinfo {author} {\bibfnamefont {I.}~\bibnamefont {Babuschkin}}, \bibinfo {author} {\bibfnamefont {K.}~\bibnamefont {Baumli}}, \bibinfo {author} {\bibfnamefont {A.}~\bibnamefont {Bell}}, \bibinfo {author} {\bibfnamefont {S.}~\bibnamefont {Bhupatiraju}}, \bibinfo {author} {\bibfnamefont {J.}~\bibnamefont {Bruce}}, \bibinfo {author} {\bibfnamefont {P.}~\bibnamefont {Buchlovsky}}, \bibinfo {author} {\bibfnamefont {D.}~\bibnamefont {Budden}}, \bibinfo {author} {\bibfnamefont {T.}~\bibnamefont {Cai}}, \bibinfo {author} {\bibfnamefont {A.}~\bibnamefont {Clark}}, \bibinfo {author} {\bibfnamefont {I.}~\bibnamefont {Danihelka}}, \bibinfo {author} {\bibfnamefont {A.}~\bibnamefont {Dedieu}}, \bibinfo {author} {\bibfnamefont {C.}~\bibnamefont {Fantacci}}, \bibinfo {author} {\bibfnamefont {J.}~\bibnamefont {Godwin}}, \bibinfo {author} {\bibfnamefont {C.}~\bibnamefont {Jones}}, \bibinfo {author} {\bibfnamefont {R.}~\bibnamefont {Hemsley}}, \bibinfo {author} {\bibfnamefont {T.}~\bibnamefont {Hennigan}}, \bibinfo {author} {\bibfnamefont {M.}~\bibnamefont {Hessel}}, \bibinfo {author} {\bibfnamefont {S.}~\bibnamefont {Hou}}, \bibinfo {author} {\bibfnamefont {S.}~\bibnamefont {Kapturowski}}, \bibinfo {author} {\bibfnamefont {T.}~\bibnamefont {Keck}}, \bibinfo {author} {\bibfnamefont {I.}~\bibnamefont {Kemaev}}, \bibinfo {author} {\bibfnamefont {M.}~\bibnamefont {King}}, \bibinfo {author} {\bibfnamefont {M.}~\bibnamefont {Kunesch}}, \bibinfo {author} {\bibfnamefont {L.}~\bibnamefont {Martens}}, \bibinfo {author} {\bibfnamefont {H.}~\bibnamefont {Merzic}}, \bibinfo {author} {\bibfnamefont {V.}~\bibnamefont {Mikulik}}, \bibinfo {author} {\bibfnamefont {T.}~\bibnamefont {Norman}}, \bibinfo {author} {\bibfnamefont {G.}~\bibnamefont {Papamakarios}}, \bibinfo {author} {\bibfnamefont {J.}~\bibnamefont {Quan}}, \bibinfo {author} {\bibfnamefont {R.}~\bibnamefont {Ring}}, \bibinfo {author} {\bibfnamefont {F.}~\bibnamefont {Ruiz}}, \bibinfo {author} {\bibfnamefont {A.}~\bibnamefont {Sanchez}}, \bibinfo {author} {\bibfnamefont {L.}~\bibnamefont {Sartran}}, \bibinfo {author} {\bibfnamefont {R.}~\bibnamefont {Schneider}}, \bibinfo {author} {\bibfnamefont {E.}~\bibnamefont {Sezener}}, \bibinfo {author} {\bibfnamefont {S.}~\bibnamefont {Spencer}}, \bibinfo {author} {\bibfnamefont {S.}~\bibnamefont {Srinivasan}}, \bibinfo {author} {\bibfnamefont {M.}~\bibnamefont {Stanojevi\'{c}}}, \bibinfo {author} {\bibfnamefont {W.}~\bibnamefont {Stokowiec}}, \bibinfo {author} {\bibfnamefont {L.}~\bibnamefont {Wang}}, \bibinfo {author} {\bibfnamefont {G.}~\bibnamefont {Zhou}},\ and\ \bibinfo {author} {\bibfnamefont {F.}~\bibnamefont {Viola}},\ }\href {http://github.com/google-deepmind} {\bibinfo {title} {The {D}eep{M}ind {JAX} {E}cosystem}} (\bibinfo {year} {2020})\BibitemShut {NoStop}%
\bibitem [{\citenamefont {Owens}\ \emph {et~al.}(2018)\citenamefont {Owens}, \citenamefont {Yachmenev}, \citenamefont {Küpper}, \citenamefont {Yurchenko},\ and\ \citenamefont {Thiel}}]{Owens:PCCP21:3496}%
  \BibitemOpen
  \bibfield  {author} {\bibinfo {author} {\bibfnamefont {A.}~\bibnamefont {Owens}}, \bibinfo {author} {\bibfnamefont {A.}~\bibnamefont {Yachmenev}}, \bibinfo {author} {\bibfnamefont {J.}~\bibnamefont {Küpper}}, \bibinfo {author} {\bibfnamefont {S.~N.}\ \bibnamefont {Yurchenko}},\ and\ \bibinfo {author} {\bibfnamefont {W.}~\bibnamefont {Thiel}},\ }\bibfield  {title} {\bibinfo {title} {The rotation–vibration spectrum of methyl fluoride from first principles},\ }\href {https://doi.org/10.1039/C8CP01721B} {\bibfield  {journal} {\bibinfo  {journal} {Phys. Chem. Chem. Phys.}\ }\textbf {\bibinfo {volume} {21}},\ \bibinfo {pages} {3496} (\bibinfo {year} {2018})},\ \Eprint {https://arxiv.org/abs/1808.04921} {arXiv:1808.04921 [physics]} \BibitemShut {NoStop}%
\bibitem [{\citenamefont {Al-Refaie}\ \emph {et~al.}(2015)\citenamefont {Al-Refaie}, \citenamefont {Yachmenev}, \citenamefont {Tennyson},\ and\ \citenamefont {Yurchenko}}]{AlRefaie:MNRAS448:1704}%
  \BibitemOpen
  \bibfield  {author} {\bibinfo {author} {\bibfnamefont {A.~F.}\ \bibnamefont {Al-Refaie}}, \bibinfo {author} {\bibfnamefont {A.}~\bibnamefont {Yachmenev}}, \bibinfo {author} {\bibfnamefont {J.}~\bibnamefont {Tennyson}},\ and\ \bibinfo {author} {\bibfnamefont {S.~N.}\ \bibnamefont {Yurchenko}},\ }\bibfield  {title} {\bibinfo {title} {{ExoMol} line lists - {VIII}. {A} variationally computed line list for hot formaldehyde},\ }\href {https://doi.org/10.1093/mnras/stv091} {\bibfield  {journal} {\bibinfo  {journal} {Mon. Not. R. Astron. Soc.}\ }\textbf {\bibinfo {volume} {448}},\ \bibinfo {pages} {1704} (\bibinfo {year} {2015})}\BibitemShut {NoStop}%
\bibitem [{\citenamefont {Conway}\ \emph {et~al.}(2020)\citenamefont {Conway}, \citenamefont {Gordon}, \citenamefont {Tennyson}, \citenamefont {Polyansky}, \citenamefont {Yurchenko},\ and\ \citenamefont {Chance}}]{Conway:AtmsChemPhys20:10015}%
  \BibitemOpen
  \bibfield  {author} {\bibinfo {author} {\bibfnamefont {E.~K.}\ \bibnamefont {Conway}}, \bibinfo {author} {\bibfnamefont {I.~E.}\ \bibnamefont {Gordon}}, \bibinfo {author} {\bibfnamefont {J.}~\bibnamefont {Tennyson}}, \bibinfo {author} {\bibfnamefont {O.~L.}\ \bibnamefont {Polyansky}}, \bibinfo {author} {\bibfnamefont {S.~N.}\ \bibnamefont {Yurchenko}},\ and\ \bibinfo {author} {\bibfnamefont {K.}~\bibnamefont {Chance}},\ }\bibfield  {title} {\bibinfo {title} {A semi-empirical potential energy surface and line list for {H}$_{2}^{16}${O} extending into the near-ultraviolet},\ }\href {https://doi.org/10.5194/acp-20-10015-2020} {\bibfield  {journal} {\bibinfo  {journal} {Atmos. Chem. Phys.,}\ }\textbf {\bibinfo {volume} {20}},\ \bibinfo {pages} {10015} (\bibinfo {year} {2020})}\BibitemShut {NoStop}%
\bibitem [{\citenamefont {Polyansky}\ \emph {et~al.}(2013)\citenamefont {Polyansky}, \citenamefont {Kozin}, \citenamefont {Ovsyannikov}, \citenamefont {Ma{\l}yszek}, \citenamefont {Koput}, \citenamefont {Tennyson},\ and\ \citenamefont {Yurchenko}}]{Polyansky:JPCA117:32}%
  \BibitemOpen
  \bibfield  {author} {\bibinfo {author} {\bibfnamefont {O.~L.}\ \bibnamefont {Polyansky}}, \bibinfo {author} {\bibfnamefont {I.~N.}\ \bibnamefont {Kozin}}, \bibinfo {author} {\bibfnamefont {R.~I.}\ \bibnamefont {Ovsyannikov}}, \bibinfo {author} {\bibfnamefont {P.}~\bibnamefont {Ma{\l}yszek}}, \bibinfo {author} {\bibfnamefont {J.}~\bibnamefont {Koput}}, \bibinfo {author} {\bibfnamefont {J.}~\bibnamefont {Tennyson}},\ and\ \bibinfo {author} {\bibfnamefont {S.~N.}\ \bibnamefont {Yurchenko}},\ }\bibfield  {title} {\bibinfo {title} {Variational calculation of highly excited rovibrational energy levels of {H$_2$O$_2$}},\ }\href {https://doi.org/https://doi.org/10.1021/jp401216g} {\bibfield  {journal} {\bibinfo  {journal} {J. Phys. Chem. A}\ }\textbf {\bibinfo {volume} {117}},\ \bibinfo {pages} {7367} (\bibinfo {year} {2013})}\BibitemShut {NoStop}%
\bibitem [{\citenamefont {Azzam}\ \emph {et~al.}(2016)\citenamefont {Azzam}, \citenamefont {Tennyson}, \citenamefont {Yurchenko},\ and\ \citenamefont {Naumenko}}]{Azzam:MNRAS460:4063}%
  \BibitemOpen
  \bibfield  {author} {\bibinfo {author} {\bibfnamefont {A.~A.~A.}\ \bibnamefont {Azzam}}, \bibinfo {author} {\bibfnamefont {J.}~\bibnamefont {Tennyson}}, \bibinfo {author} {\bibfnamefont {S.~N.}\ \bibnamefont {Yurchenko}},\ and\ \bibinfo {author} {\bibfnamefont {O.~V.}\ \bibnamefont {Naumenko}},\ }\bibfield  {title} {\bibinfo {title} {{ExoMol} molecular line lists -- {XVI}. the rotation-vibration spectrum of hot {H$_2$S}},\ }\href {https://doi.org/10.1093/mnras/stw1133} {\bibfield  {journal} {\bibinfo  {journal} {Mon. Not. R. Astron. Soc.}\ }\textbf {\bibinfo {volume} {460}},\ \bibinfo {pages} {4063} (\bibinfo {year} {2016})}\BibitemShut {NoStop}%
\bibitem [{\citenamefont {Azzam}\ \emph {et~al.}(2015)\citenamefont {Azzam}, \citenamefont {Lodi}, \citenamefont {Yurchenko},\ and\ \citenamefont {Tennyson}}]{Azzam:JQSRT161:41}%
  \BibitemOpen
  \bibfield  {author} {\bibinfo {author} {\bibfnamefont {A.~A.~A.}\ \bibnamefont {Azzam}}, \bibinfo {author} {\bibfnamefont {L.}~\bibnamefont {Lodi}}, \bibinfo {author} {\bibfnamefont {S.~N.}\ \bibnamefont {Yurchenko}},\ and\ \bibinfo {author} {\bibfnamefont {J.}~\bibnamefont {Tennyson}},\ }\bibfield  {title} {\bibinfo {title} {The dipole moment surface for hydrogen sulfide {H$_2$S}},\ }\href {https://doi.org/10.1016/j.jqsrt.2015.03.029} {\bibfield  {journal} {\bibinfo  {journal} {J. Quant. Spectrosc. Radiat. Transf.}\ }\textbf {\bibinfo {volume} {161}},\ \bibinfo {pages} {41} (\bibinfo {year} {2015})}\BibitemShut {NoStop}%
\bibitem [{\citenamefont {Tew}\ and\ \citenamefont {Mizukami}(2016)}]{Tew:JPCA120:49}%
  \BibitemOpen
  \bibfield  {author} {\bibinfo {author} {\bibfnamefont {D.~P.}\ \bibnamefont {Tew}}\ and\ \bibinfo {author} {\bibfnamefont {W.}~\bibnamefont {Mizukami}},\ }\bibfield  {title} {\bibinfo {title} {\emph{Ab initio} vibrational spectroscopy of \emph{cis}-and \emph{trans}-formic acid from a global potential energy surface},\ }\href {https://doi.org/https://doi.org/10.1021/acs.jpca.6b09952} {\bibfield  {journal} {\bibinfo  {journal} {J. Phys. Chem. A}\ }\textbf {\bibinfo {volume} {120}},\ \bibinfo {pages} {9815} (\bibinfo {year} {2016})}\BibitemShut {NoStop}%
\bibitem [{\citenamefont {Polyansky}\ \emph {et~al.}(2016)\citenamefont {Polyansky}, \citenamefont {Ovsyannikov}, \citenamefont {Kyuberis}, \citenamefont {Lodi}, \citenamefont {Tennyson}, \citenamefont {Yachmenev}, \citenamefont {Yurchenko},\ and\ \citenamefont {Zobov}}]{Polyansky:JMS327:21}%
  \BibitemOpen
  \bibfield  {author} {\bibinfo {author} {\bibfnamefont {O.~L.}\ \bibnamefont {Polyansky}}, \bibinfo {author} {\bibfnamefont {R.~I.}\ \bibnamefont {Ovsyannikov}}, \bibinfo {author} {\bibfnamefont {A.~A.}\ \bibnamefont {Kyuberis}}, \bibinfo {author} {\bibfnamefont {L.}~\bibnamefont {Lodi}}, \bibinfo {author} {\bibfnamefont {J.}~\bibnamefont {Tennyson}}, \bibinfo {author} {\bibfnamefont {A.}~\bibnamefont {Yachmenev}}, \bibinfo {author} {\bibfnamefont {S.~N.}\ \bibnamefont {Yurchenko}},\ and\ \bibinfo {author} {\bibfnamefont {N.~F.}\ \bibnamefont {Zobov}},\ }\bibfield  {title} {\bibinfo {title} {Calculation of rotation-vibration energy levels of the ammonia molecule based on an \emph{ab initio} potential energy surface},\ }\href {https://doi.org/https://doi.org/10.1016/j.jms.2016.08.003} {\bibfield  {journal} {\bibinfo  {journal} {J. Mol. Spectrosc.}\ }\textbf {\bibinfo {volume} {327}},\ \bibinfo {pages} {21} (\bibinfo {year} {2016})}\BibitemShut {NoStop}%
\bibitem [{\citenamefont {Owens}(2024)}]{Owens:PCCP26:17684}%
  \BibitemOpen
  \bibfield  {author} {\bibinfo {author} {\bibfnamefont {A.}~\bibnamefont {Owens}},\ }\bibfield  {title} {\bibinfo {title} {A highly accurate potential energy surface for carbonyl sulphide {(OCS)}: how important are the \emph{ab initio} calculations?},\ }\href {https://doi.org/10.1039/D4CP01205D} {\bibfield  {journal} {\bibinfo  {journal} {Phys. Chem. Chem. Phys.}\ }\textbf {\bibinfo {volume} {26}},\ \bibinfo {pages} {17684} (\bibinfo {year} {2024})}\BibitemShut {NoStop}%
\bibitem [{\citenamefont {Owens}\ \emph {et~al.}(2024)\citenamefont {Owens}, \citenamefont {Yurchenko},\ and\ \citenamefont {Tennyson}}]{Owens:MNRAS530:4004}%
  \BibitemOpen
  \bibfield  {author} {\bibinfo {author} {\bibfnamefont {A.}~\bibnamefont {Owens}}, \bibinfo {author} {\bibfnamefont {S.~N.}\ \bibnamefont {Yurchenko}},\ and\ \bibinfo {author} {\bibfnamefont {J.}~\bibnamefont {Tennyson}},\ }\bibfield  {title} {\bibinfo {title} {Exomol line lists – {LVIII}. {H}igh-temperature molecular line list of carbonyl sulphide {(OCS)}},\ }\href {https://doi.org/10.1093/mnras/stae1110} {\bibfield  {journal} {\bibinfo  {journal} {Mon. Not. R. Astron. Soc.}\ }\textbf {\bibinfo {volume} {530}},\ \bibinfo {pages} {4004} (\bibinfo {year} {2024})}\BibitemShut {NoStop}%
\end{thebibliography}%

\onecolumngrid%
\listofnotes%
\end{document}